# Multi-advisor Learning-based Control for Event-driven Home Energy Management Toward Cost Efficiency and Energy Resilience

Haoxuan Dong[a], Liangcai Xu[a], Hussain Kazmi[b], and Maomao Hu[a*]

[a] Department of the Built Environment, National University of Singapore, Singapore 117566, Singapore

[b] Department of Electrical Engineering, KU Leuven, Leuven 3001, Belgium

[*] Corresponding author, E-mail address: maomaohu@nus.edu.sg

**Abstract:** Residential buildings increasingly integrate photovoltaic generation, energy storage systems, battery electric vehicles, heat pumps, and flexible household appliances. Maximizing the utilization of variable and uncertain onsite photovoltaic generation while maintaining thermal comfort and minimizing operating costs becomes increasingly complex, given limited battery storage capacity and demand-side flexibility. The need to ensure vehicle mobility readiness and household energy resilience during extreme-weather-induced power outages makes this coordination even more challenging. To address these challenges, this study proposes an event-driven home energy management (HEM) strategy using multi-advisor learning-based control (MALC) to reduce operating costs and enhance energy resilience. Six operating events are defined to characterize major supply-side disturbances and demand-side service requirements, providing the basis for the HEM problem formulation. Function-oriented advisors translate the current operating context into structured control intents, which are assembled into candidate actions and screened for physical feasibility and resilience-related service risks. A multi-head multilayer perceptron network predicts the mobility, service, thermal, cost, grid import, and photovoltaic curtailment outcomes of candidate actions to support resilience-prioritized online ranking. The proposed MALC is evaluated using a representative residential study in Singapore under randomized operating scenarios. Compared with rule-based control, schedule-aware rule-based control, and model predictive control, MALC achieves zero missed departures across 8,000 cases and reduces the mean net electricity cost by 24.12%, 24.73%, and 9.33%, respectively. Furthermore, MALC reduces the mean single-step computation time by 80.70% relative to model predictive control. These results demonstrate the effectiveness of the proposed event-driven HEM strategy in enhancing cost efficiency and energy resilience while improving computational efficiency.

| **Acronyms** | | | |
| --- | --- | --- | --- |
| BEV | Battery electric vehicle | NEC | Net electricity cost |
| CTD | Cumulative thermal discomfort | PV | Photovoltaic |
| GIE | Grid-imported energy | PVCR | PV curtailment ratio |
| HEM | Home energy management | RBC | Rule-based control |
| HES | Home energy system | RL | Reinforcement learning |
| MALC | Multi-advisor learning-based control | SGD | Singapore dollar |
| MDR | Missed departure rate | SOC | State of charge |
| MILP | Mixed-integer linear programming | SA-RBC | Schedule-aware RBC |
| MLP | Multilayer perceptron | USR | Unmet-service rate |
| MPC | Model predictive control | | |

# 1. Introduction

Modern homes are increasingly being transformed by electrification, decentralization, and digital connectivity into grid-interactive residential energy systems [1, 2]. Such systems may integrate rooftop photovoltaic (PV) generation, behind-the-meter home batteries, battery electric vehicles (BEVs) connected through bidirectional chargers, heat pump-based space conditioning, flexible household appliances, and the utility grid [3, 4]. As a result, a home is no longer merely a passive electricity load, but a grid-interactive residential energy hub that coordinates distributed energy resources, home battery storage, BEV-based mobile storage, building thermal inertia, and schedulable demand [5]. This transition has made home energy management (HEM) central to the operation of modern residential energy systems [5-7].

HEM encompasses the systematic monitoring and coordinated control of residential energy consumption, generation, and storage in response to energy availability and operational requirements [8]. It aims to enhance energy resilience, maintain thermal comfort and appliance service continuity, ensure BEV mobility readiness, and reduce operating costs [5, 6]. These objectives are inherently coupled. For example, uncontrolled BEV charging may increase peak grid import, whereas smart charging can shift charging demand to periods with lower tariffs, higher PV availability, or lower grid stress [9]. Discharging from a home battery or a bidirectionally connected BEV can improve outage support and reduce grid import, but it also depletes stored energy that may be required for subsequent mobility, backup supply, or cost-saving operation [10, 11]. Heat pump operation further couples energy cost and thermal comfort, because heating and cooling loads provide demand-side flexibility but remain constrained by indoor thermal comfort requirements and building thermal dynamics [12]. Existing HEM studies generally fall into three categories: rule-based control (RBC), model-based control, and learning-based control.

RBC HEM determines control actions using predefined priorities, thresholds, and operating modes according to observed system states. Pipattanasomporn et al. [13] proposed a priority-based RBC strategy for residential demand response, where high power appliances were scheduled according to load priorities and comfort preferences to satisfy a utility requested household demand limit. Ajitha et al. [14] developed an IoT-enabled home energy management system that coordinates household appliance scheduling and PV-based battery storage through programmable load categorization to reduce electricity costs and peak demand. Jafari et al. [15] combined RBC with offline two dimensional dynamic programming for a residential hybrid renewable energy system. The method used offline optimization to support real-time power flow coordination among PV panels, a fuel cell, battery storage, and the utility grid. RBC HEM is computationally efficient, transparent, and easy to implement. However, its performance depends on manually specified thresholds, priority orders, and mode switching logic, which limits its ability to anticipate time-coupled constraints and coordinate coupled operating conditions [5].

Model-based HEM determines control actions using explicit mathematical models of residential energy systems and their operational constraints. By optimizing distributed energy resources, flexible loads, storage devices, and grid exchange based on these models, it provides a systematic framework for coordinating coupled residential energy resources. Paterakis et al. [16] formulated a mixed-integer linear programming (MILP) controller for day ahead smart household scheduling under demand response, covering flexible appliances, electric vehicles, storage, distributed generation, and grid interaction. Yousefi et al. [4] developed a stochastic model predictive control (MPC) framework for a PV equipped residential system with a heat pump and a plug-in electric vehicle, coordinating thermal comfort and vehicle charging under cost and degradation considerations. de Lima et al. [17] developed an MILP-based home energy scheduling framework that evaluates battery cycle and calendar aging under different operating conditions. These studies show that optimization-based HEM can handle constraints and provide interpretable coordinated scheduling. However, its online implementation may become computationally demanding and sensitive to model and forecast errors when residential energy resources, service constraints, and uncertain operating conditions are tightly coupled [7].

Learning-based HEM learns control policies from data or system interaction, making it suitable for residential systems with nonlinear, uncertain, and user-dependent operating conditions. Wang et al. [18] combined stochastic optimization and reinforcement learning for day-ahead HEM to address environmental and user-behavior uncertainties while coordinating electricity costs, thermal comfort, and mobility requirements. Zhang et al. [19] developed a multi-agent deep reinforcement learning (RL) framework for HEM under PV and electricity-price uncertainties, with explicit consideration of operational constraints. Mansour et al. [20] applied soft actor-critic to home plug-in electric vehicle charging and discharging under real-time pricing, considering both grid-to-vehicle and vehicle-to-home operation. Huy et al. [21] developed a supervised learning-based HEM strategy that learns near-optimal charging and discharging actions of energy storage systems and electric vehicles to support real-time energy scheduling.

Nevertheless, direct RL and multi-agent RL still raise deployment concerns in HEM, especially regarding feasibility, training stability, generalization, and interpretability [22, 23]. Direct action prediction through supervised learning may also require additional mechanisms to ensure operational feasibility under varying conditions. These concerns are particularly relevant for resilient HEM because residential controllers must coordinate hybrid decisions across appliance service levels, home battery and BEV power, thermal comfort, BEV departure readiness, grid import limits, and event-dependent device availability [6, 7]. Recent studies have incorporated physical constraints into state-dependent candidate action construction to reduce infeasible decisions in learning-based energy management [24]. However, coordinated HEM under compound disturbances further requires the explicit consideration of mobility readiness, household service continuity, and thermal comfort during action selection. Therefore, a key challenge is to exploit learning-based adaptability while preserving feasibility and service reliability in residential energy systems.

This paper proposes an event-driven HEM strategy using multi-advisor learning-based control (MALC) toward cost efficiency and energy resilience. Rather than directly mapping observations to control actions, MALC constructs structured candidate actions, evaluates them using a deterministic feasibility evaluator, and selects an admissible action using a learned network. This design combines learning-based adaptability with deterministic feasibility preservation. First, we formulate an HEM problem for grid-interactive residences subject to heterogeneous supply-side disturbances and demand-side service requirements. Six operating events are defined to distinguish feasibility shaping disturbances from service requirement conditions, with each event characterized by an activation state and severity level to represent individual and compound operating conditions. Second, we develop a learning-based control framework in which function-oriented advisors generate structured control intents that are assembled into candidate actions and screened through deterministic one-step feasibility and service risk evaluation. Third, we design a multi-head multilayer perceptron (MLP) network to predict multiple outcomes of candidate actions and rank the retained candidates. This enables resilience-prioritized multi-objective selection without direct action regression or collapsing all objectives into a single training reward.

The remainder of this paper is organized as follows. Section 2 introduces the home energy system (HES). Section 3 presents the HEM formulation and control challenges. Section 4 describes the proposed event-driven HEM strategy. Section 5 reports the simulation results, and Section 6 concludes the paper.

## 2. System Description and Methodology Overview

### *2.1 System Description*

*1) Configuration.* We consider a grid-connected HES equipped with rooftop PV, a behind-the-meter home battery, a bidirectional charger connected to a BEV, a heat pump for cooling, and general household appliances, as shown in Fig. 1. The HEM controller coordinates the operation and energy flows among these components. PV generation is used to serve household demand and charge the home battery or the BEV when feasible. When local generation and stored energy are insufficient, the remaining demand is supplied by grid import, subject to grid operating limits. When PV generation exceeds local demand and available charging capacity, surplus PV power can be exported to the grid or curtailed. Direct storage-to-grid discharge from either the home battery or the BEV is not considered. Discharging from both storage devices is used only to support household demand.

The grid interface follows a fixed electricity import tariff and a fixed PV export credit and may experience reduced exchange capacity or complete outages. PV output, home battery availability, and charging capability may also vary under weather or device-related disturbances. The BEV provides mobility-related flexibility through its plug-in availability, state of charge (SOC), and trip energy requirements. The heat pump regulates indoor temperature within a prescribed comfort range, while household appliances are represented as aggregated loads with discrete service levels. This configuration captures the key coupling among grid interaction, local generation, stationary and mobile storage, thermal comfort, mobility readiness, and appliance service continuity.

*2) System Disturbances and Requirements.* HES operation is affected by both supply-side disturbances and demand-side service requirements. These factors change the feasible operating region, alter the urgency of household services, and reshape the priority among grid use, PV utilization, home battery operation, BEV charging and discharging, heat pump control, and appliance service.

Supply-side disturbances mainly reduce available energy supply or actuator capability. Typical examples include grid outages, grid exchange capability reduction, abrupt PV generation shortfall, and storage and charger transfer capability reductions. Depending on their type, these disturbances may remove external energy exchange, restrict admissible power transfer, reduce local renewable availability, or constrain storage charging and discharging. They therefore tighten the physical operating region and reduce the flexibility available to maintain household services.

Demand-side service requirements mainly arise from BEV departure-readiness risk and household demand stress. BEV departure-readiness risk increases when the remaining time before departure is insufficient to reach the target SOC under the available charging capability. Household demand stress occurs when heat pump operation, appliance service, and BEV charging compete for limited shared resources. These conditions do not necessarily alter device-level physical limits, but they increase the likelihood of unmet mobility, thermal-comfort, or appliance-service requirements.

This distinction motivates the operating event formulation, where supply-side disturbances are represented as feasibility shaping events and demand-side service requirements are represented as service events. This representation allows the controller to capture both constraint tightening and service urgency without enumerating all scenario combinations.

## *2.2 Methodology Overview*

The overall research methodology, shown in Fig. 2, follows a three-stage workflow comprising HES modeling, event-driven HEM strategy design, and simulation-based evaluation. First, a physics-based HES model is developed to characterize the coupled power flow, operating states, and physical constraints of the household energy resources. Second, an operating event characterization method identifies changes in physical feasibility and service requirements, based on which the proposed MALC determines the HES control action through function-oriented advisor formulation, feasible candidate generation, and candidate evaluation and selection. Key techniques include feasibility evaluation, a multi-head MLP, and admissibility scoring. Third, randomized cases are generated based on a representative Singapore residence and evaluated using benchmark controllers, followed by performance analysis across randomized cases, ablation and sensitivity analysis, and representative-week analysis. The details of each stage are presented in the following sections.

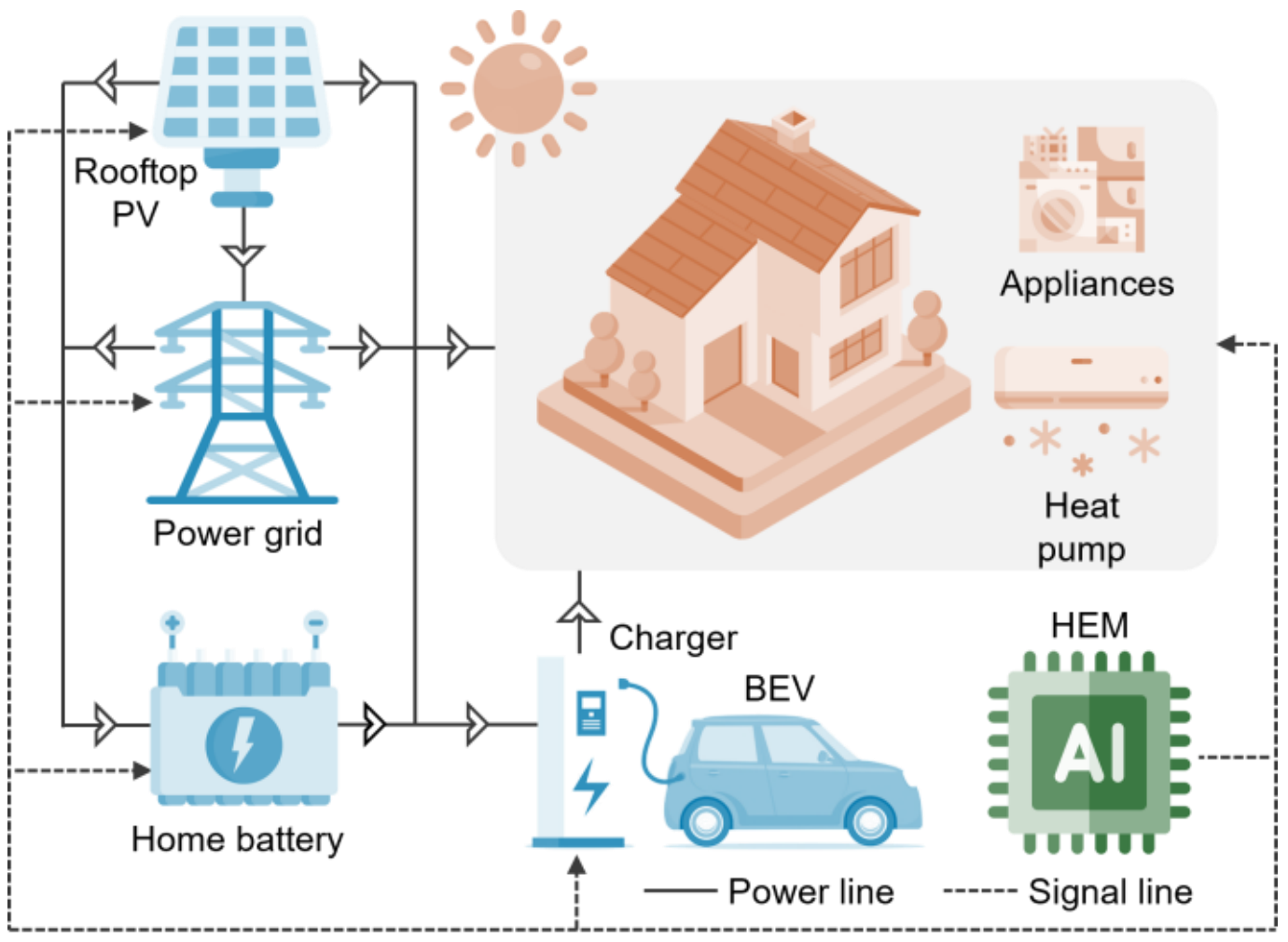

**Fig. 1.** Schematic configuration of the representative HES.

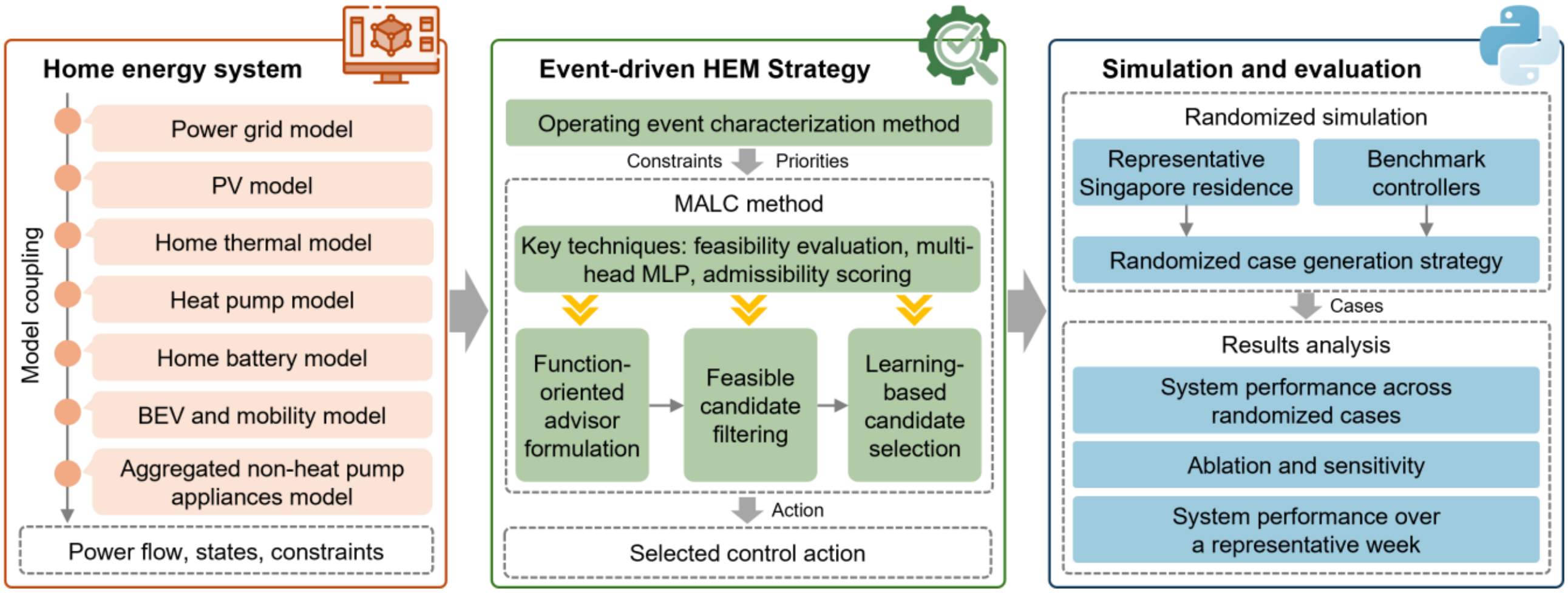

**Fig. 2.** Overall research methodology for event-driven home energy management.

## 3. Problem Formulation and Control Challenges

### *3.1 System Modeling*

The considered horizon contains $\mathcal{T}$ time steps with sampling interval $\Delta t$. At each time step $t \in \{1, \ldots, \mathcal{T}\}$, the home energy bus satisfies the power balance in Eq. (1), with household wiring losses neglected [16]:

$$P_{grid}^t + P_{pv}^t + P_{bat}^t + P_{bev}^t + P_{um}^t = P_{hp}^t + P_{app}^t \tag{1}$$

where $P_{grid}^t$ is the grid exchange power, with positive values for grid import and negative values for grid export. $P_{pv}^t$ is the utilized PV power. $P_{bat}^t$ and $P_{bev}^t$ are the net powers of the home battery and BEV, respectively, where positive values indicate discharge and negative values indicate charge. $P_{hp}^t$ is the heat pump electrical power, $P_{app}^t$ is the aggregated power demand of the served appliances excluding the heat pump, and $P_{um}^t$ is the unmet supply slack. The value of $P_{um}^t$ is determined by the power balance projection and is not a directly executable device command. It is nonnegative and represents the residual power shortage after accounting for available supply, storage operation, and intentional appliance curtailment. A positive value indicates that the requested power demand cannot be fully supplied.

The home energy bus balance integrates the power exchanges among the grid, PV system, heat pump, home battery, BEV, and household appliances. In this study, the grid is modeled as a bidirectional connection with electricity import, PV export, and the corresponding tariffs under normal, limited, and outage conditions. The PV model captures time varying availability, derating, utilization, and curtailment. A solar-aware 2R2C model describes the evolution of indoor and wall temperatures under outdoor temperature, solar irradiance, and heat pump cooling [25]. The heat pump model relates cooling capacity to electrical power consumption. The home battery model describes charging and discharging power, efficiency, SOC evolution, and operating limits. The BEV is modeled as a schedule-dependent energy resource that must satisfy mobility requirements while providing charging and vehicle-to-home flexibility when connected [26]. Non-heat pump appliances are aggregated into three service tiers to represent prioritized service and controllable curtailment. Detailed component models and operational constraints are provided in Appendix 1.

### *3.2 Problem Formulation*

At time $t$, the HES state $x^t$ is defined as

$$x^t = [T_{in}^t, T_w^t, S_{bat}^t, S_{bev}^t]^\top \tag{2}$$

where $T_{in}^t$ and $T_w^t$ are the indoor air temperature and building wall temperature at time $t$, respectively. $S_{bat}^t$ and $S_{bev}^t$ are the SOCs of the home battery and BEV, respectively.

The control vector $u^t$ is denoted by

$$u^t = [P_{grid}^t, P_{pv}^t, P_{um}^t, P_{bat,c}^t, P_{bat,d}^t, P_{bev,c}^t, P_{bev,d}^t, u_{hp}^t, \beta^t, b_{bev,0}^t, b_{bev,d}^t, b_{bev,n}^t, b_{bev,h}^t, z_{app,1}^t, z_{app,2}^t, z_{app,3}^t]^\top \tag{3}$$

where $P_{bat,c}^t$ and $P_{bat,d}^t$ are the home battery charging and discharging powers, respectively. $P_{bev,c}^t$ and $P_{bev,d}^t$ are the BEV charging and discharging powers, respectively. $u_{hp}^t \in [0,1]$ is the normalized heat pump request, and $\beta^t \in \{0,1\}$ is the heat pump on-off state. $b_{bev,0}^t$, $b_{bev,d}^t$, $b_{bev,n}^t$, and $b_{bev,h}^t$ are the BEV idle, discharging, normal power charging, and high power charging mode indicators, respectively. $z_{app,1}^t$, $z_{app,2}^t$, and $z_{app,3}^t$ are the service indicators of the three appliance priority tiers, respectively. Note that $P_{grid}^t$, $P_{pv}^t$, and $P_{um}^t$ are subsequently determined through the deterministic power balance projection and are therefore not independently selected control variables.

The exogenous input $\omega^t$ includes environmental conditions, grid and PV availability, electricity prices, BEV mobility information, and appliance demand, is defined as:

$$\omega^t = [T_{out}^t, I_s^t, \delta^t, \alpha^t, \bar{P}_{grid}^t, \phi_{imp}^t, \phi_{exp}^t, \zeta^t, D^t, P_{app,1}^t, P_{app,2}^t, P_{app,3}^t]^\top \tag{4}$$

where $T_{out}^t$ is the outdoor temperature, $I_s^t$ is the solar irradiance, $\delta^t$ is the PV availability factor, and $\bar{P}_{grid}^t$ is the effective grid exchange capacity. $\alpha^t \in \{0,1,2\}$ is the grid operating mode, where 0, 1, and 2 denote normal operation, exchange limitation, and outage, respectively. $\phi_{imp}^t$ and $\phi_{exp}^t$ are the electricity import tariff and export credit, respectively. $\zeta^t$ is the BEV plug-in status, where $\zeta^t = 1$ indicates that the BEV is connected to the charger. $D^t$ is the trip distance associated with a departure at time $t$and is zero when no departure occurs. $P_{app,1}^t$, $P_{app,2}^t$, and $P_{app,3}^t$ are the power demands of the three appliance priority tiers, respectively.

Let $\mathcal{S}^t$ denote available schedule information at time $t$, including planned BEV departures and plug-in periods, the corresponding mobility requirements, thermal comfort service periods, and appliance schedules. The schedule information is supplied to the controller together with $x^t$ and $\omega^t$, but it does not independently alter the instantaneous physical constraints.

The HEM problem jointly considers mobility readiness, appliance service continuity, thermal comfort, electricity cost, grid dependence, and PV utilization. Rather than combining these objectives into a single scalar goal, the optimization objective is represented by

$$\min_{\{u^t\}_{t=1}^{\mathcal{T}}} J = [J_{MDR}, J_{USR}, J_{CTD}, J_{NEC}, J_{GIE}, J_{PVCR}]^\top \tag{5}$$

where $J_{MDR}$ is the missed-departure rate (MDR) of BEV, $J_{USR}$ is the unmet-service rate (USR), $J_{CTD}$ is the cumulative thermal discomfort (CTD), $J_{NEC}$ is the net electricity cost (NEC), $J_{GIE}$ is the grid-imported energy (GIE), and $J_{PVCR}$ is the PV curtailment ratio (PVCR). The definitions of these six metrics are provided in Appendix 2.

Accordingly, $J_{MDR}$, $J_{USR}$, and $J_{CTD}$ form the resilience-oriented objective group, representing mobility readiness, household service continuity, and thermal comfort, respectively. $J_{NEC}$, $J_{GIE}$, and $J_{PVCR}$ form the economic and energy-oriented group, representing net electricity cost, grid dependence, and PV utilization. Resilience objectives are prioritized. Economic performance is optimized among actions that maintain acceptable mobility, service, and thermal outcomes. Under severe disturbances, when these requirements cannot all be satisfied, actions with lower resilience risks are prioritized. Device switching is also considered in control decision-making.

The HEM problem is subject to the system dynamics and operational constraints:

$$x^{t+1} = f(x^t, u^t, \omega^t), t = 1, \ldots, \mathcal{T} \tag{6a}$$

$$h(x^t, u^t, \omega^t) = 0, t = 1, \ldots, \mathcal{T} \tag{6b}$$

$$g(x^t, u^t, \omega^t) \leq 0, t = 1, \ldots, \mathcal{T} \tag{6c}$$

where $f(\cdot)$ is the state transition of HES, $h(\cdot) = 0$ enforces the home energy bus balance in Eq. (1), and $g(\cdot) \leq 0$ collects the remaining operational constraints. These include grid and PV limits, device power limits, physical SOC bounds, home battery and BEV charging-discharging exclusivity, BEV plug-in and charger mode consistency, heat pump operating consistency, appliance service priorities, and the prohibition of direct home battery to grid or BEV to grid discharge.

BEV departure readiness, thermal comfort, controllable appliance service, and home battery reserve are treated as resilience-prioritized requirements rather than non-relaxable physical constraints. This formulation defines the overall control objectives and operational constraints of the HEM problem. Rather than directly solving the full-horizon optimization problem, the proposed MALC addresses these objectives through sequential selection from a finite set of physically feasible candidate actions at each control step.

### *3.3 Control Challenges*

The formulated HEM problem is a mixed-integer, multi-objective problem with strong temporal coupling. Its solution is complicated by the interactions among device operation, service requirements, system dynamics, and time-varying disturbances. These characteristics lead to three main control challenges.

*Challenge 1: How to characterize complex HES operating conditions?* The grid, PV system, home battery, BEV, heat pump, and household appliances are coupled through power balance, SOC evolution, thermal dynamics, mobility schedules, service requirements, and device availability. Disturbances and demand requirements affect the system differently. Some directly reduce grid, PV, storage, or charger capability, while others increase mobility or household-service urgency without changing physical limits. Since several conditions may occur simultaneously, a compact operating-event representation is needed to distinguish their types, activation states, and severity levels and to describe individual and compound operating conditions without enumerating all possible scenario combinations.

*Challenge 2: How to preserve feasibility in coordinated control?* The optimization problem contains continuous power variables and discrete operating modes across multiple devices. Each selected action must satisfy non-relaxable physical constraints, including power balance, device limits, SOC bounds, charging and discharging exclusivity, BEV plug-in consistency, and operating-mode requirements. Meanwhile, mobility readiness, thermal comfort, appliance service, and home battery reserve should be maintained whenever available resources permit. Under severe disturbances, these resilience requirements may conflict. The controller must therefore distinguish physical infeasibility from relaxable service deficiencies and prioritize feasible candidates with lower resilience risks.

*Challenge 3: How to balance cost and resilience among feasible actions?* Multiple feasible actions may produce different outcomes in mobility readiness, appliance service, thermal comfort, electricity cost, grid import, and PV curtailment. These objectives are coupled and hierarchical because economic improvement should not compromise critical mobility or household services. Direct finite-horizon optimization may become computationally demanding as the hybrid decision space and temporal coupling increase. Fixed rule-based control cannot adequately compare the future consequences of alternative actions. Direct RL-based control may generate actions that violate physical feasibility or compromise critical household services under rare but high-impact conditions. A suitable controller must therefore preserve explicit resilience priorities and efficiently compare the multidimensional outcomes of feasible actions.

Taken together, these challenges require a control framework that can characterize complex operating conditions, preserve physical feasibility, and balance cost efficiency and energy resilience among admissible actions. Accordingly, this study develops an event-driven HEM, as detailed in Section 4.

## 4. Proposed Event-driven HEM Strategy

### *4.1 Control Framework Overview*

To achieve cost efficiency and energy resilience control under diverse operating conditions, this study develops an event-driven HEM strategy that combines operating event characterization with the MALC framework, as illustrated in Fig. 3. At each time step, heterogeneous supply-side disturbances and demand-side service requirements are represented by the event vector $\mathbb{E}^t$, which is combined with $x^t$, $\omega^t$, and $\mathcal{S}^t$ to construct the control context. Based on this context, function-oriented advisors generate structured intents for mobility, thermal comfort, resilience reserve, PV utilization, grid cost, and appliance service. These intents are assembled into candidate actions and evaluated using the deterministic HES model to preserve physical feasibility and identify resilience-related deficiencies. A multi-head MLP network then predicts the MDR, USR, CTD, NEC, GIE, and PVCR consequences of the retained candidates, enabling resilience-prioritized and cost-aware selection.

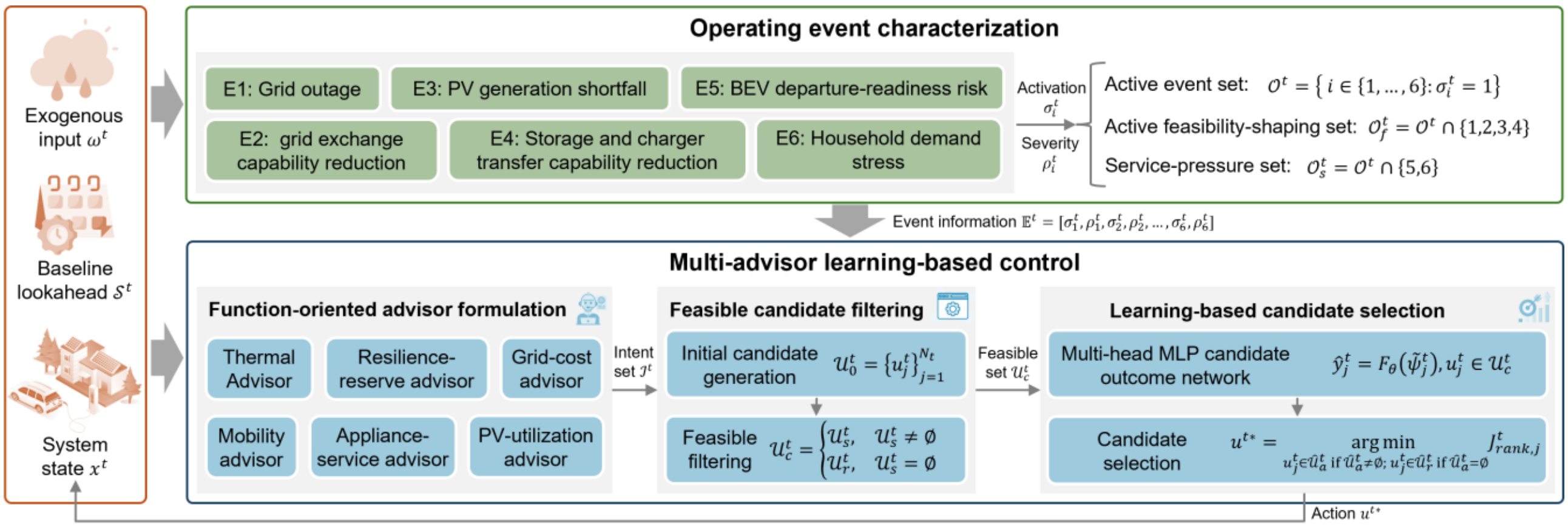

**Fig. 3**. Framework of the proposed event-driven HEM strategy.

### *4.2 Operating Event Characterization*

Following the analysis in Section 2.1, supply-side disturbances and demand-side requirements are represented by a compact set of operating events that describe changes in physical feasibility and service requirements. The event representation at time $t$ is defined as

$$\mathbb{E}^t = [\mathcal{E}_1^t, \mathcal{E}_2^t, \cdots, \mathcal{E}_6^t]^\top, \mathcal{E}_i^t = [\sigma_i^t, \rho_i^t], i \in \{1,2,\cdots,6\} \tag{7}$$

where $\sigma_i^t \in \{0,1\}$ and $\rho_i^t \in [0,1]$ are the activation and severity of event $i$, respectively. Events $\mathcal{E}_1^t$, $\mathcal{E}_2^t$, $\mathcal{E}_3^t$, and $\mathcal{E}_4^t$ are feasibility shaping events because they directly modify grid, PV, storage, or charger capability. Events $\mathcal{E}_5^t$ and $\mathcal{E}_6^t$ are service requirement events because they characterize increased competition for available power and energy without independently redefining device-level physical limits. The six operating events are defined as follows.

Event 1 ($\mathcal{E}_t^1$) denotes grid outage and captures the complete loss of grid import and export capability. Event 2 ($\mathcal{E}_t^2$) describes grid exchange capability reduction while the grid remains connected. Event 3 ($\mathcal{E}_t^3$) captures PV generation shortfall caused by an abrupt reduction in the available PV power. Event 4 ($\mathcal{E}_t^4$) characterizes storage and charger transfer capability reduction through reduced admissible charging or discharging capability of the home battery and BEV interface. Event 5 ($\mathcal{E}_t^5$) identifies BEV departure-readiness risk when normal-power charging is insufficient to satisfy the departure requirement within the remaining charging time. Event 6 ($\mathcal{E}_t^6$) indicates household demand stress associated with elevated pre-control household demand or limited grid exchange capability. Detailed activation and severity formulations for the six operating events are provided in Appendix 3.

The operating events are generally not mutually exclusive, although the grid outage and grid exchange capability reduction events are mutually exclusive by definition. The sets of active events, feasibility shaping events, and service requirement events are defined as

$$\mathcal{O}^t = \{ i \in \{1, \ldots, 6\} \mid \sigma_i^t = 1\} \tag{8}$$

$$\mathcal{O}_f^t = \mathcal{O}^t \cap \{1,2,3,4\} \tag{9}$$

$$\mathcal{O}_s^t = \mathcal{O}^t \cap \{5,6\} \tag{10}$$

Events in $\mathcal{O}_f^t$ tighten the feasible operating region by reducing grid exchange, PV availability, or storage and charger transfer capability. Their effects are therefore incorporated into the corresponding physical constraints before candidate evaluation. Events in $\mathcal{O}_s^t$ characterize increased mobility or household service requirements within the remaining feasible region and influence the priorities used for candidate generation and selection.

The event vector $\mathbb{E}^t$ is combined with $x^t$, $\omega^t$, and $\mathcal{S}^t$ to construct the control context. Simultaneously active events represent compound operating stress. This event representation allows the controller to distinguish normal operation, individual disturbances, service requirements, and compound operating conditions without explicitly enumerating all possible scenario combinations.

### *4.3 Multi-advisor Learning-based Control*

Based on the HEM formulation in Section 3 and the operating event representation in Section 4, the proposed MALC strategy determines the HES control action. Unlike a direct learning-based controller, the learned model does not directly map the observation to unconstrained actions. Instead, it evaluates a finite set of model-informed control candidates whose immediate physical and service consequences have already been examined by a deterministic evaluator. The proposed MALC consists of function-oriented intent generation, candidate construction, deterministic feasibility evaluation, candidate outcome prediction, and resilience-prioritized online selection.

*1) Function-oriented Advisor Formulation.* Rather than assigning a separate controller to each operating event, the MALC uses six function-oriented advisors to generate structured control intents: mobility, thermal, resilience reserve, PV utilization, grid cost, and appliance service advisors. The mobility advisor generates BEV charging and discharging intents. The thermal advisor generates heat pump operating intents. The resilience reserve advisor generates home battery reserve and shortage support intents. The PV utilization advisor specifies PV allocation preferences. The grid cost advisor generates cost aware grid use and charging deferral intents. The appliance service advisor determines appliance service levels. Their detailed inputs, activation conditions, and intent generation logic are provided in Appendix 4.

This design is suitable for compound operating conditions because multiple events may simultaneously compete for grid capacity, PV generation, stored energy, and controllable demand. Each advisor addresses one control function without independently determining the complete HES action. Let $\mathcal{K}$ denote the advisor index set. For each $i \in \mathcal{K}$, advisor $\mathcal{A}_i$ generates a finite intent set from the relevant elements of the current state, exogenous input, event vector, and available schedule information:

$$\mathcal{I}_i^t = \mathcal{A}_i(x^t, \omega^t, \mathbb{E}^t, \mathcal{S}^t) \tag{11}$$

The relevant schedule information, including planned BEV departures, plug-in periods, comfort service periods, and appliance schedules, is used by the corresponding advisors. Each advisor extracts only the information required for its corresponding control function. MALC does not receive realized future weather conditions or operating events and does not rely on external weather or PV forecast products. It uses only the available baseline timetable and causal information derived from current observations. The advisor-specific intent sets are collected as $\mathcal{I}^t = \{\mathcal{I}_i^t\}_{i \in \mathcal{K}}$. These intents represent functionality-specific operating alternatives. They are subsequently assembled into complete candidate actions and passed to the deterministic feasibility evaluator.

*2) Feasible Candidate Filtering.* Given $\mathcal{I}^t$, compatible advisor intents are assembled into a finite initial candidate set:

$$\mathcal{U}_0^t = \left\{u_j^t\right\}_{j=1}^{N_t} \tag{12}$$

where $N_t$ is the number of initial candidates constructed at time $t$, and $j$ is the candidate index.

Each candidate follows the action structure of $u^t$ defined in Eq. (3), while structurally incompatible or internally conflicting intent combinations are excluded during assembly. For each candidate $u_j^t$, the deterministic evaluator applies the one step HES model to obtain the candidate evaluation vector:

$$d_j^t = \left[(d_{phy,j}^t)^\top, g_{mob,j}^t, (d_{res,j}^t)^\top\right]^\top \tag{13}$$

where $d_{phy,j}^t$ contains the physical feasibility diagnostics, $g_{mob,j}^t$ is the BEV departure reachability gap used in subsequent candidate screening, and $d_{res,j}^t$ contains the unmet supply, unserved appliance power, thermal risk, , home battery reserve gap, and precooling gap. The evaluator also computes the next-step state and immediate cost and energy outcomes for candidate evaluation and offline label generation.

The physically feasible candidate set is defined as

$$\mathcal{U}_p^t = \left\{u_j^t \in \mathcal{U}_0^t : d_{phy,j}^t \preceq \varepsilon_{phy}\right\} \tag{14}$$

where $\preceq$ denotes component wise inequality and $\varepsilon_{phy}$ contains small numerical tolerances. Physical feasibility has the highest priority during subsequent screening.

Within the physically feasible set, the resilience admissible candidate set is defined as

$$\mathcal{U}_s^t = \{u_j^t \in \mathcal{U}_p^t : g_{mob,j}^t \leq \varepsilon_{mob}, d_{res,j}^t \preceq \varepsilon_{res}\} \tag{15}$$

where $\varepsilon_{mob}$ and $\varepsilon_{res}$ are the mobility- and service-related tolerances, respectively.

Under severe operating stress, no physically feasible candidate may satisfy all service risk tolerances. In this case, the relaxed candidate set contains a single candidate selected according to a lexicographic order:

$$\mathcal{U}_r^t \& = \{u_{j_r}^t\}, j_r \& = \underset{j:u_j^t \in \mathcal{U}_0^t}{\arg\operatorname{lexmin}}\ \ell_j^t \tag{16}$$

The lexicographic order prioritizes physical feasibility, BEV departure reachability, near-departure readiness, outage reserve and precooling requirements, household service, thermal comfort, and BEV reserve, followed by immediate electricity cost, grid import, and PV curtailment. The priority assigned to BEV readiness reflects the fixed departure deadlines and the irreversible nature of missed departures. This criterion minimizes unrecoverable mobility energy deficits rather than maximizing BEV SOC or charging power, thereby preserving flexibility for household energy coordination whenever departure requirements remain reachable. Economic objectives are not allowed to offset larger service-related risks at this stage.

The candidate set passed to the network is therefore

$$\mathcal{U}_c^t = \begin{cases} \mathcal{U}_s^t, & \mathcal{U}_s^t \neq \emptyset \\ \mathcal{U}_r^t, & \mathcal{U}_s^t = \emptyset \end{cases} \tag{17}$$

This two-stage screening procedure separates non-negotiable physical feasibility from resilience-related service requirements. Under normal conditions, the network evaluates service safe candidates. When the resilience admissible set is empty, a single fallback candidate is retained according to the prescribed lexicographic order. Detailed diagnostic definitions and lexicographic ordering are provided in Appendix 5.

*3) Learning-based Candidate Selection.* The network is trained to predict the one-step consequence of applying each candidate over the one-step control interval. For candidate $u_j^t$, the target vector $y_j^t$ is

$$y_j^t = [y_{MDR,j}^t, y_{USR,j}^t, y_{CTD,j}^t, y_{NEC,j}^t, y_{GIE,j}^t, y_{PVCR,j}^t]^\top \tag{18}$$

where the six components represent the outcome targets associated with MDR, USR, CTD, NEC, GIE, and PVCR.

The targets are generated through one-step counterfactual candidate evaluation. At each sampled state, every retained candidate is applied to the deterministic one-step HES model to obtain its immediate contribution and next-step evaluation results. The behavior policy then selects and executes one control-eligible candidate to advance the HES trajectory, while the outcomes of the other evaluated candidates are retained as counterfactual training labels. Each target therefore represents the candidate-specific consequence over the current control step.

For CTD, the thermal risk evaluated using the next-step indoor temperature is recorded, while the one-step contributions to NEC and GIE are recorded directly. The MDR-related target is binary and equals one if a missed departure occurs within the current step or the BEV reachability gap induced by the candidate action exceeds a prescribed numerical tolerance, and zero otherwise. Therefore, the MDR-related target is distinct from $J_{\mathrm{MDR}}$, which reports the realized MDR over the evaluation horizon.

Because USR and PVCR are ratios, their numerator and denominator contributions are calculated separately for each candidate before the corresponding ratios are obtained. For USR, these quantities represent unserved and requested appliance energy. For PVCR, they represent curtailed and available PV energy. A ratio is set to zero when its denominator is zero, and the corresponding numerator and denominator quantities are retained as auxiliary training targets.

This construction provides candidate-specific outcome labels without requiring an independent trajectory rollout for every candidate. The resulting targets represent one-step candidate consequences rather than outcomes accumulated through behavior-policy continuation. Detailed offline supervised multi-head MLP training is provided in Appendix 6.

*(a) Multi-head MLP network for candidate outcome:* The network is implemented as a multi-head MLP with a shared feature extraction backbone and specific output heads [27]. The shared backbone learns common representations of the HES operating condition and candidate characteristics, while the individual heads capture the different statistical properties and scales of the six prediction targets. For candidate $j$, the network input is

$$\psi_j^t = \left[x^t, \omega^t, \mathbb{E}^t, \mathcal{S}^t, \xi_j^t\right]^\top \tag{19}$$

where $\xi_j^t$ contains the candidate control variables and advisor participation indicators. Thus, $x^t$, $\omega^t$, $\mathbb{E}^t$, and $\mathcal{S}^t$ describe the common operating context, whereas $\xi_j^t$ characterizes the control configuration and advisor participation. All input features are available before candidate selection, with no access to realized future operating conditions. The network learns a data-driven representation of model-evaluated candidate outcomes. Before training and online evaluation, all input features are standardized using the feature-wise mean and standard deviation obtained from the training set. The same statistics are retained during deployment to maintain consistency between offline training and online inference.

The shared backbone consists of three fully connected layers with layer normalization, ReLU activation, and dropout. Layer normalization improves numerical stability across heterogeneous input features, while dropout is used to reduce overfitting. Six task specific heads generate the primary candidate outcome predictions:

$$\hat{y}_j^t = \left[\hat{y}_{MDR,j}^t, \hat{y}_{USR,j}^t, \hat{y}_{CTD,j}^t, \hat{y}_{NEC,j}^t, \hat{y}_{GIE,j}^t, \hat{y}_{PVCR,j}^t\right]^\top \tag{20}$$

where $\hat{y}_{MDR,j}^t$, $\hat{y}_{USR,j}^t$, $\hat{y}_{CTD,j}^t$, $\hat{y}_{NEC,j}^t$, $\hat{y}_{GIE,j}^t$, and $\hat{y}_{PVCR,j}^t$ denote the predicted candidate consequences for the six targets defined in Eq. (18). In particular, $\hat{y}_{MDR,j}^t$ predicts the binary mobility risk target rather than the realized MDR. Nonnegative mappings are applied to the MDR-related, CTD, and GIE outputs. The USR and PVCR outputs are obtained through occurrence probability gating, while NEC remains unconstrained because net electricity cost may be negative.

Additional occurrence heads are introduced for MDR, USR, CTD, and PVCR because these targets contain a large proportion of zero valued samples. These heads estimate whether the corresponding candidate consequence exceeds its metric specific occurrence threshold, helping the network distinguish rare positive outcomes from negligible values. For USR and PVCR, auxiliary heads further predict the numerator and denominator quantities underlying the two ratios. This auxiliary supervision preserves the associated energy information and improves prediction when similar percentages arise from different energy magnitudes.

The shared backbone and auxiliary tasks allow related prediction problems to benefit from common operating features while retaining metric specific outputs. The network estimates only the consequences of candidate actions and does not directly generate the HES control action.

*(b) Resilience-prioritized candidate selection:* During online operation, the trained network evaluates each candidate $u_j^t \in \mathcal{U}_c^t$. The selection procedure first limits predicted service and thermal risks while preserving the best available BEV readiness, and then ranks the retained candidates according to economic and resilience performance.

For USR and PVCR, the predictions are obtained by combining the occurrence probability with the corresponding nonnegative magnitude:

$$\hat{y}_{k,j}^t = \text{sigmoid}\left(a_{k,j}^t\right) \text{softplus}\left(b_{k,j}^t\right),\ k \in \{\text{USR}, \text{PVCR}\} \tag{21}$$

where $\hat{y}_{k,j}^t$ is the direct prediction. $a_{k,j}^t$ and $b_{k,j}^t$ are the outputs of the occurrence classification head and magnitude head for metric $k$, respectively.

The minimum departure reachability gap and near-departure readiness gap among the retained candidates are

$$\begin{gathered} g_{mob,min}^t = \min_{u_j^t \in \mathcal{U}_c^t} g_{mob,j}^t \\ g_{near,min}^t = \min_{u_j^t \in \mathcal{U}_c^t} g_{near,j}^t \end{gathered} \tag{22}$$

The predicted admissible set is then defined as

$$\hat{\mathcal{U}}_a^t = \left\{ u_j^t \in \mathcal{U}_c^t : \begin{gathered} \hat{y}_{k,j}^t \le \varepsilon_k,\ \forall k \in \{\text{USR}, \text{CTD}\}, \\ g_{mob,j}^t \le g_{mob,min}^t + \Delta_{mob}, \\ g_{near,j}^t \le g_{near,min}^t + \Delta_{near} \end{gathered} \right\} \tag{23}$$

where $\varepsilon_k$ is the admissibility threshold for metric $k$, and $\Delta_{mob}$ and $\Delta_{near}$ limit deterioration from the best available departure reachability and near-departure readiness, respectively. The predicted MDR-related outcome is incorporated into the subsequent resilience risk score. The deterministic mobility-readiness gaps and the predicted MDR-related outcome provide complementary mobility protection. The deterministic gaps evaluate departure reachability and near-departure charging progress under the currently known schedule, SOC, and charging limits. In contrast, the predicted MDR-related outcome captures the mobility risk associated with the candidate action over the current control step. Their combined use limits deterioration in departure reachability while allowing the network to distinguish candidate-specific mobility risks among candidates with similar deterministic readiness.

To distinguish resilience risk among candidates, the predicted resilience risk score is defined as

$$\hat{R}_j^t = \sum_{k\in\{\mathrm{MDR,USR,CTD}\}} w_k^r \left[\hat{y}_{k,j}^t - r_k\right]^+ \tag{24}$$

where $[v]^+ = \max(0, v)$, $r_k$ is the metric-specific risk tolerance, and $w_k^r$ is the corresponding risk weight.

To construct a fallback set when $\hat{\mathcal{U}}_a^t$ is empty, a readiness preserving candidate set is first constructed to preserve departure reachability and near-departure readiness whenever jointly attainable.

$$\mathcal{U}_m^t = \left\{u_j^t \in \mathcal{U}_c^t : g_{mob,j}^t \leq g_{mob,min}^t + \varepsilon_{mob}\right\} \tag{25}$$

If near-departure readiness can also be preserved, the candidate set is further restricted to satisfy the corresponding readiness condition. The relaxed predicted risk set is then

$$\hat{\mathcal{U}}_{r,p}^t = \left\{u_j^t \in \mathcal{U}_m^t : \hat{R}_j^t \leq \min_{u_l^t \in \mathcal{U}_m^t} \hat{R}_l^t + \varepsilon_R\right\} \tag{26}$$

where $\varepsilon_R \geq 0$ is an adaptive risk tolerance determined by the maximum of a prescribed absolute tolerance and a relative tolerance proportional to the minimum predicted resilience risk.

To account for immediate economic and energy outcomes, a deterministic evaluation score is defined as

$$J_{imm,j}^t = \& y_{NEC,j}^t + w_{gie} y_{GIE,j}^t + w_{spill} E_{spill,j}^t + w_{sw,imm} s_{sw,j}^t + p_{headroom,j}^t \tag{27}$$

where $y_{NEC,j}^t$, $y_{GIE,j}^t$, and $E_{spill,j}^t$ denote the immediate electricity cost, grid-imported energy, and curtailed PV energy, respectively. $s_{sw,j}^t$ measures device switching, and $p_{headroom,j}^t$ represents the penalty for insufficient PV absorption headroom. The corresponding weights are denoted by $w_{gie}$, $w_{spill}$, and $w_{sw,imm}$.

The online ranking score is

$$J_{rank,j}^t = \& w_R \hat{R}_j^t + w_{NEC} \hat{y}_{NEC,j}^t + w_{GIE} \hat{y}_{GIE,j}^t + w_{PVCR} \hat{y}_{PVCR,j}^t + w_{imm} J_{imm,j}^t + p_j^t \tag{28}$$

where $w_R$,$w_{NEC}$, $w_{GIE}$, $w_{PVCR}$, and $w_{imm}$ are the corresponding ranking weights. $p_j^t$ accounts for additional penalties and rewards associated with device switching, grid-based charging, nonurgent BEV charging, and home battery charging under low grid import.

The candidate action is selected as

$$u_{sel}^t = \begin{cases} \arg\min\limits_{u_j^t \in \hat{\mathcal{U}}_a^t} J_{rank,j}^t, & \hat{\mathcal{U}}_a^t \neq \emptyset \\ \arg\min\limits_{u_j^t \in \hat{\mathcal{U}}_{r,p}^t} J_{rank,j}^t, & \hat{\mathcal{U}}_a^t = \emptyset \end{cases} \tag{29}$$

where $u_{sel}^t$ is the selected HES control action. Before execution, the selected action undergoes economic refinement, resilience protection, and power balance projection to obtain the final HES control action $u^{t*}$.

After the final feasibility check, the selected action is applied to the HES, and the system state is updated as

$$x^{t+1} = f(x^t, u^{t*}, \omega^t) \tag{30}$$

The updated state, exogenous input, schedule information, event vector, and previously executed action are then used to construct the operating context for the next control step. This procedure is repeated over the considered horizon.

MALC therefore confines learning to candidate outcome prediction and selection. The advisors generate structured alternatives, the deterministic evaluator preserves immediate physical feasibility and identifies resilience-related deficiencies, and the network selects a resilience-prioritized and cost-aware action from the retained candidates. The selected action is subsequently applied to the HES, completing the closed loop control process.

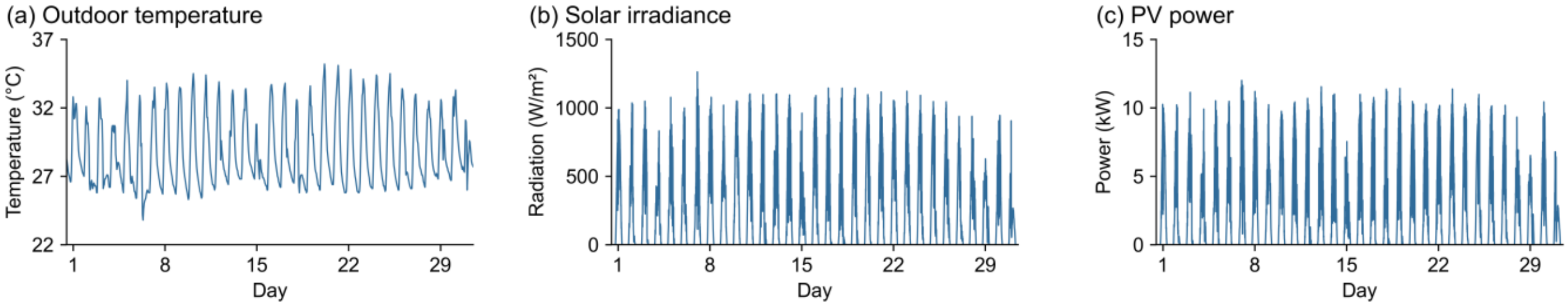

**Fig. 4.** Profiles of outdoor temperature, solar irradiance, and PV power.

# 5. Results and Discussion

## *5.1 Simulation Setup*

The simulation is implemented in Python using the discrete-time HES model in Section 3.1 and Appendix 1. The control interval is 900s, and each simulation case spans seven consecutive days. All experiments are conducted on a workstation with an Intel Core Ultra 9 265K processor, 64 GB of RAM, and an NVIDIA GeForce RTX 5090 GPU.

*1) Representative Singapore Residence.* This study considers a representative Singapore residence equipped with rooftop PV, a home battery, a bidirectionally connected BEV, a heat pump, and commonly used household appliances. The building thermal model is developed by generating thermal response data with EnergyPlus [28] and identifying a 2R2C model from these outputs following the method presented in [25]. The March 2026 profiles include outdoor temperature and PV power from the residential data and solar irradiance from the corresponding typical meteorological year file [29], as shown in Fig. 4. A baseline timetable represents typical occupancy patterns, BEV mobility, heat pump operation, and appliance use. Detailed system parameters, thermal model parameters, tariffs, schedules, and initial conditions are provided in Appendix 7.

*2) Randomized Case Generation.* Each case uses a seven-day segment sampled at a whole-day starting point from the March 2026 environmental profiles. The baseline timetable defines typical BEV mobility, plug-in availability, occupancy patterns, heat pump operation, and appliance use. For the stochastic scenarios, activity timing and relative variations in activity duration, appliance power consumption, and trip distance are sampled uniformly within the prescribed bounds, while discretionary appliance activation follows the probabilities specified in Appendix 7. Operating disturbances are then sampled subject to their duration, availability, and placement constraints and superimposed on the randomized schedules. The disturbance settings are selected to reflect local operating conditions in Singapore. For example, PV derating is restricted to suitable daylight periods, while some compound-stress events may be temporally aligned rather than sampled independently.

Seven scenario families are considered: baseline without injected events; grid stress; PV drop stress; mobility stress; storage and charger derating; household demand requirement; and compound stress involving multiple event types. The baseline and five individual-event scenarios each comprise 1,000 cases, while the compound stress scenario comprises 2,000 cases, yielding 8,000 cases per controller. All controllers are evaluated under identical environmental profiles, schedules, disturbances, initial states, and physical parameters for each case, with access to schedule information following their respective definitions. Although a single residential configuration is considered, extensive scenario randomization enables performance evaluation under diverse operating conditions. Performance metrics are defined in Section 3.2, while randomization distributions, parameter ranges, and event settings are provided in Appendix 7.

*3) Benchmark Controllers.* Three benchmark controllers are considered: RBC, Schedule-aware RBC (SA-RBC), and MPC. All methods use the same system model, constraints, scenarios, and evaluation settings.

The RBC uses fixed logic based on current HES states [13, 30]. It regulates the heat pump using temperature thresholds and hysteresis, prioritizes PV supply to household demand, and coordinates storage and grid exchange according to the remaining power balance. Under grid limitation or outage, it sequentially reduces home battery charging and nonurgent BEV charging, curtails Tier 3 and Tier 2 appliances, and further increases home battery discharge. Vehicle-to-home support is enabled during grid outages when necessary. Tier 1 demand is always retained in the service commands. The RBC does not use future schedule information.

The SA-RBC controller extends RBC by incorporating the fixed baseline household timetable [31], including planned BEV trips, appliance schedules, and heat pump off periods. It strengthens BEV charging near departure, adjusts the home battery reserve according to upcoming mobility and service needs, and prioritizes PV supply to urgent BEV charging. SA-RBC therefore provides a schedule-aware fixed-logic benchmark.

The MPC controller applies receding horizon optimization to the HEM problem formulated in Section 3.2, using a prediction horizon of 24 steps (6h) [32]. At each control step, the current measured HES state is used as the initial condition, and the subsequent states are propagated over the prediction horizon through the HES dynamics. The resulting MILP is solved using HiGHS [33], and only the first control action is applied. Future schedules are taken from the baseline timetable, while weather and PV are forecast from current observations and time of day profiles. The objective adopts a weighted formulation that penalizes unserved household demand, BEV departure energy shortfalls, thermal comfort violations, appliance curtailment, electricity cost, grid import, PV curtailment, storage and BEV throughput, and unnecessary changes in device operating modes. Larger weights are assigned to service-related penalties.

*4) MALC Parameter Configuration.* Following parameter tuning under validation scenarios, the MALC parameters are selected to balance data coverage, prediction accuracy, action diversity, reserve capability, and computational efficiency. The training dataset contains 3,441,600 stratified samples from 956 seven-day simulated rollouts covering baseline, individual-event, compound-event, and stress-enriched cases using safe, random-safe, and ε-greedy-safe selection. At each sampled HES state, multiple retained candidates can contribute separate training samples, while only one candidate is executed to advance the simulated trajectory. The validation dataset contains 1,574,149 samples from 172 separately generated seven-day rollouts. The training and validation datasets use distinct scenario seeds and non-overlapping weather periods. The multi-head MLP network takes 73 input features and uses three shared hidden layers with 128, 128, and 64 neurons and a dropout rate of 0.05. It is trained using AdamW with a learning rate of 0.0007, a weight decay of 0.00001, a batch size of 2,048, and a maximum of 32 epochs. The early-stopping patience is set to 8 epochs, and the checkpoint with the best validation score, obtained at epoch 27, is used for deployment. The candidate cap and home battery SOC target are set to 16 and 0.95, respectively.

## *5.2 Performance of the Multi-head MLP Network*

This subsection evaluates the reliability of the multi-head MLP network used for online candidate selection. The primary MDR-related output predicts mobility risk associated with missed BEV departures or candidate-induced departure reachability gaps and is evaluated using a calibration curve and the Brier score. The remaining heads, namely USR, CTD, NEC, GIE, and PVCR, predict continuous candidate outcomes and are evaluated by comparing predicted and true values in scatter plots, together with the coefficient of determination ($R^2$).

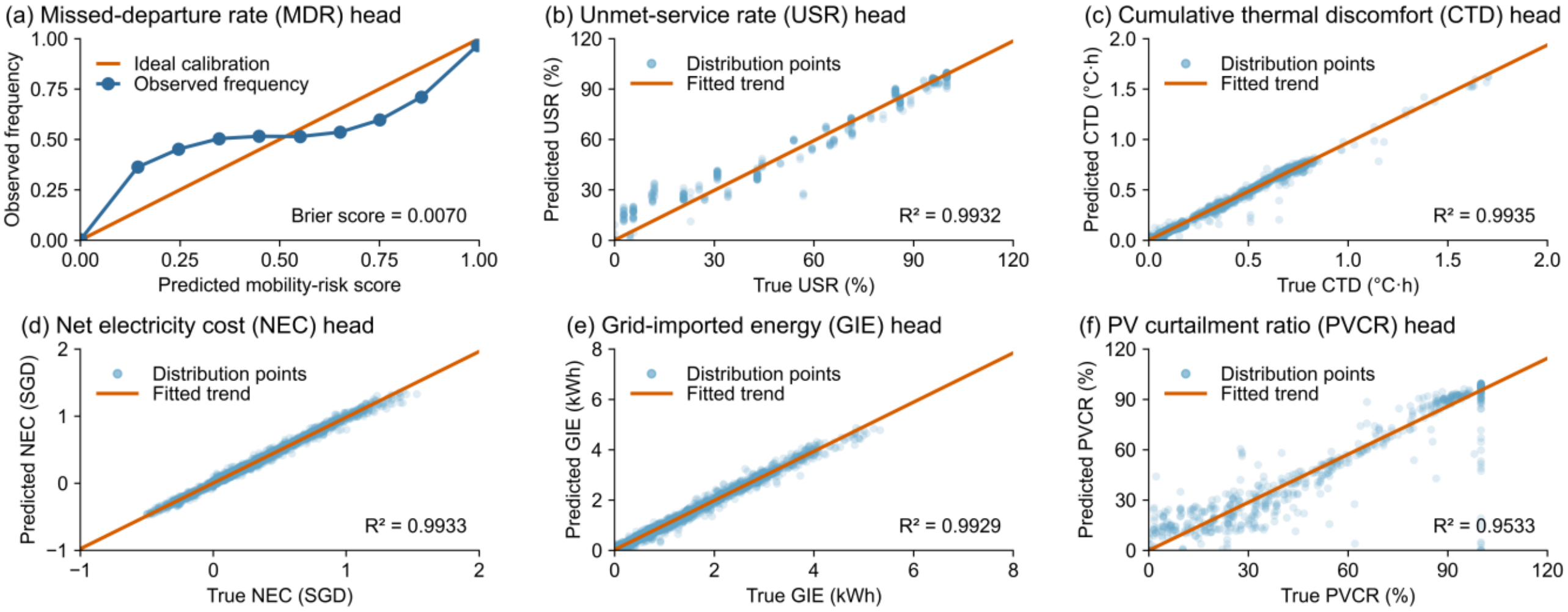

**Fig. 5.** Prediction accuracy of the multi-head MLP network.

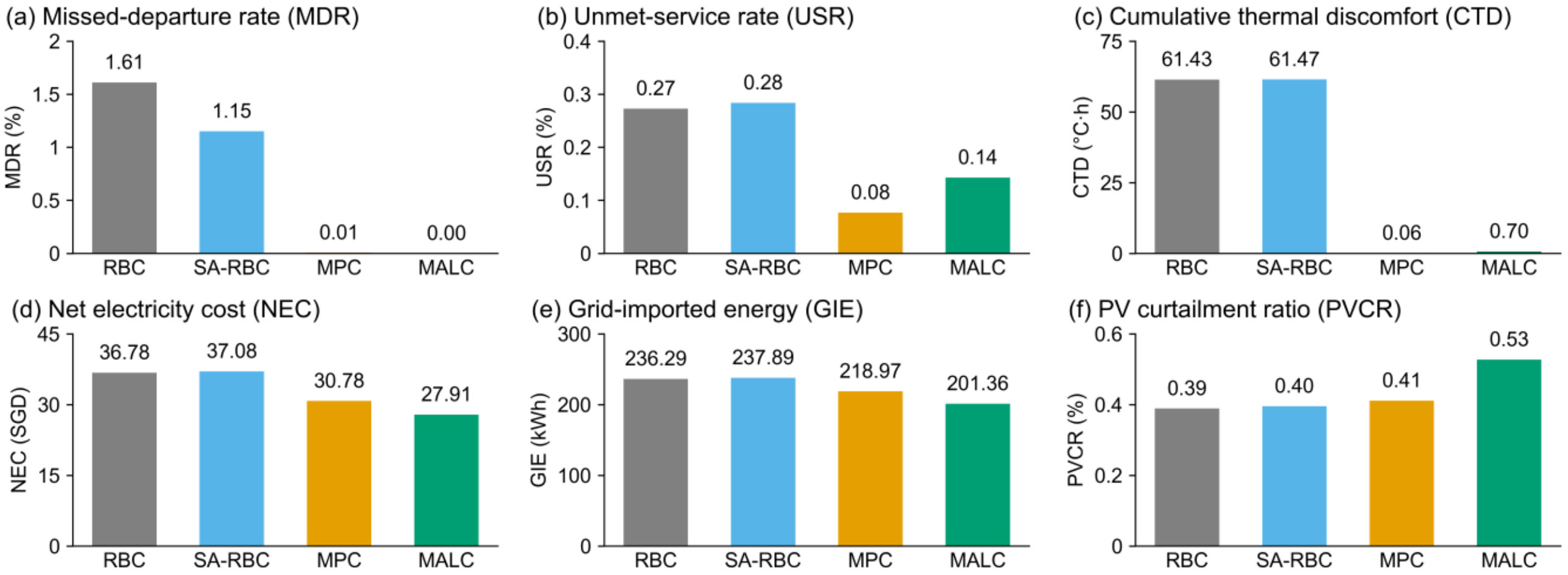

**Fig. 6.** Mean performance comparison of the four strategies across the six primary metrics.

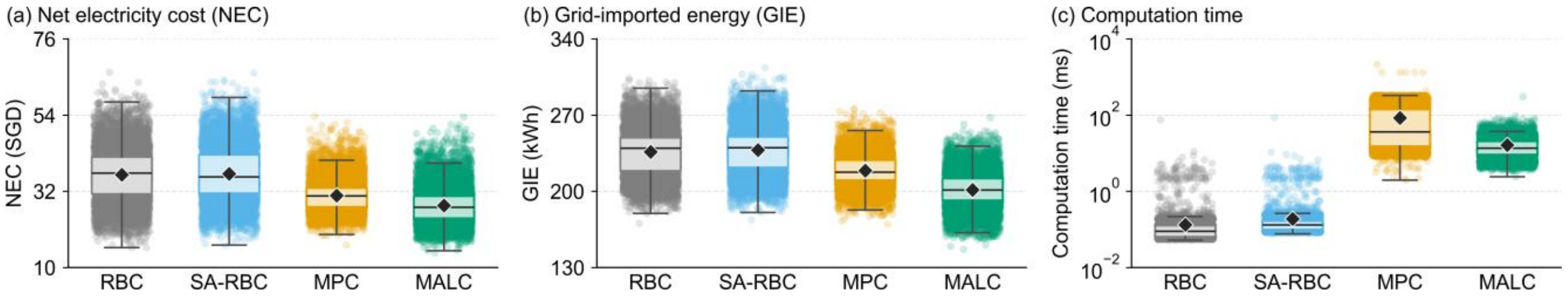

**Fig. 7.** Distributions of NEC, GIE, and computation time across randomized cases.

As shown in Fig. 5, the primary MDR-related output achieves a Brier score of 0.0070, indicating a low overall mobility risk prediction error. Although some test bins deviate from ideal calibration, the predicted mobility risk scores generally reflect the observed positive-label frequency and can therefore support mobility risk assessment during candidate selection. The five continuous heads also exhibit strong agreement between their predictions and the corresponding held-out target values. Their $R^2$ values are 0.9932 for USR, 0.9933 for NEC, 0.9935 for CTD, 0.9929 for GIE, and 0.9533 for PVCR. The GIE, USR, NEC, and CTD predictions are concentrated closely around the fitted trend, while PVCR shows several larger deviations near boundary values but retains high overall accuracy. These results demonstrate the ability of the network to approximate model-evaluated candidate outcomes, supporting its use for resilience-prioritized and cost-aware candidate ranking across different operating conditions. The contribution of the learning-based candidate selection procedure to system-level control performance is further examined in Section 5.4.

### *5.3 System Performance Across Randomized Cases*

This subsection evaluates the four control strategies across the randomized cases. Fig. 6 presents the aggregated primary metrics as grouped bar charts comparing the four strategies. For each strategy, MDR is calculated by dividing the total number of missed BEV departures by the total number of scheduled BEV departures across all evaluated cases, whereas USR, CTD, NEC, GIE, and PVCR are averaged across cases. Fig. 7 further compares the episode-level distributions of NEC and GIE and the step-level computation time distributions.

In Fig. 6, RBC and SA-RBC exhibit similar overall performance. SA-RBC reduces MDR from 1.61% to 1.15%, corresponding to a relative reduction of 28.60%. Missed departures decrease from 1,000 to 714 out of 62,047 scheduled departures per strategy. However, its USR and CTD increase slightly, while NEC increases from 36.78SGD to 37.08SGD and GIE increases slightly from 236.29kWh to 237.89kWh. These results indicate that schedule awareness improves BEV departure readiness but does not substantially improve thermal comfort, household service, or energy-related performance.

Both MPC and MALC substantially outperform RBC and SA-RBC in mobility readiness, thermal comfort, electricity cost, and grid import, as shown in Fig. 6. MPC records four missed departures out of 62,047 scheduled departures, while MALC records zero over the same departures. Compared with MPC, MALC also reduces NEC from 30.78SGD to 27.91SGD (9.33%) and GIE from 218.97kWh to 201.36kWh (8.04%). These improvements are accompanied by small absolute increases in USR, CTD, and PVCR relative to MPC, while all three metrics remain low in absolute terms. As shown in Figs. 7(a) and 7(b), the NEC and GIE distributions are consistent with the mean results, further confirming lower economic cost and grid dependence for MALC while maintaining strong resilience performance.

The computation time results in Fig. 7(c) reveal a clear efficiency difference. RBC and SA-RBC require only 0.13ms and 0.19ms per step on average, respectively. MPC has the highest computational burden, with a mean computation time of 84.32ms and a maximum of 2,148.78ms. In contrast, MALC reduces the mean computation time to 16.27ms, corresponding to an 80.70% reduction relative to MPC, while its maximum computation time is 307.34ms. Therefore, the maximum computation time of MPC is nearly seven times that of MALC.

Overall, MALC substantially outperforms RBC and SA-RBC in mobility readiness, electricity cost, and grid dependence, while providing a favorable overall balance relative to MPC. Compared with MPC, MALC achieves lower MDR, NEC, and GIE, with small absolute increases in USR, CTD, and PVCR, while reducing mean computation time. Although the maximum computation times of both MPC and MALC are well below the 900 s control interval, these results are obtained on a relatively powerful computer. Given the typically more limited computational resources of practical HEM controllers, higher computational efficiency remains desirable.

## *5.4 Ablation and Sensitivity Analysis*

This subsection first examines the contributions of multi-advisor candidate generation and learning-based candidate selection to justify the architectural design of MALC. Further ablation and sensitivity analyses are conducted to evaluate the contributions of key control mechanisms and the effects of design parameters. Each analysis is conducted over 1,000 randomized seven-day cases, with a separate case set used for the architectural ablation.

*1) Architectural Ablation.* Table 1 summarizes two MALC variants constructed by separately removing multi-advisor candidate generation and learning-based candidate selection. In the first variant, a rule-based controller generates a single routine candidate based on current operating conditions. The heat pump is controlled using indoor temperature thresholds, the home battery is charged with surplus PV or discharged to meet household demand, and the connected BEV is charged toward a fixed SOC target of 80% when grid supply is available. The emergency candidate, feasibility screening, and learning-based candidate selection are retained. Relative to this variant, full MALC reduces mean NEC, GIE, and CTD by 18.32%, 9.44%, and 58.09%, respectively. Both NEC and GIE decrease by at least 10% in 52.8% of cases, while mean USR and PVCR increase slightly. These results demonstrate the effectiveness of multi-advisor candidate generation in enriching control alternatives and improving energy coordination.

In the second variant, learning-based candidate selection, including MLP-based scoring and economic ranking, is replaced by a fixed selection rule, while multi-advisor candidate generation is retained. The first eligible candidate in the original generation order is selected after feasibility screening and BEV departure-readiness checks, subject to the home battery reserve safeguard. Full MALC achieves 5.76% lower mean NEC and 2.90% lower mean GIE, with reductions in 94.2% and 93.9% of cases, respectively. Mean USR and CTD also decrease, while PVCR increases slightly. All three configurations record zero missed departures across 7,759 scheduled departures. These results support the architectural design of MALC combining multi-advisor candidate generation with learning-based candidate selection.

**Table 1**
Ablation analysis of multi-advisor candidate generation and learning-based candidate selection.

| Strategy | MDR | USR | CTD | NEC | GIE | PVCR |
| --- | --- | --- | --- | --- | --- | --- |
| MALC without multi-advisor generation | 0% | 0.06% | 1.42℃·h | 34.03SGD | 221.29kWh | 0.59% |
| MALC without learning-based candidate selection | 0% | 0.13% | 0.67℃·h | 29.50SGD | 206.38kWh | 0.58% |
| Full MALC | 0% | 0.12% | 0.59℃·h | 27.80SGD | 200.39kWh | 0.63% |

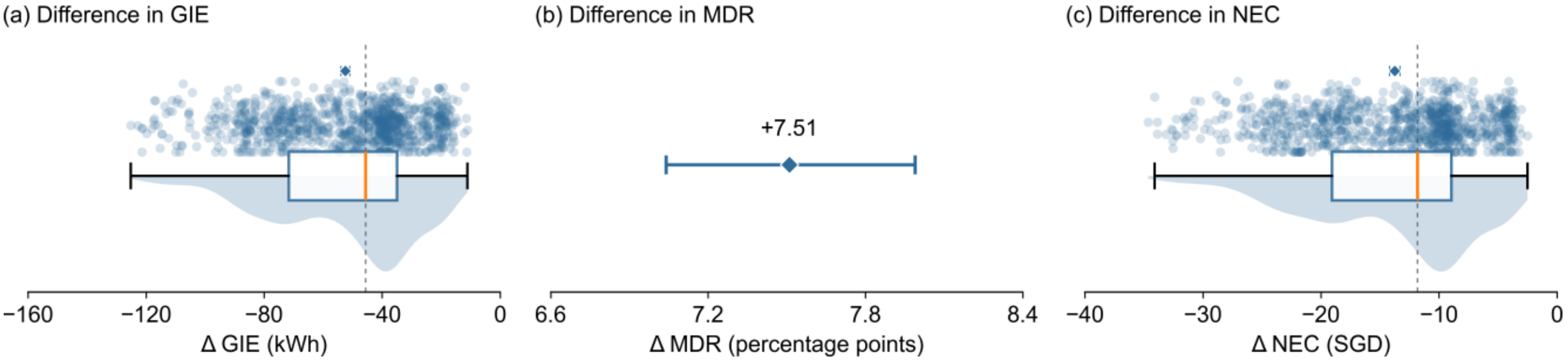

**Fig. 8.** Ablation analysis of MALC with and without mobility readiness protection.

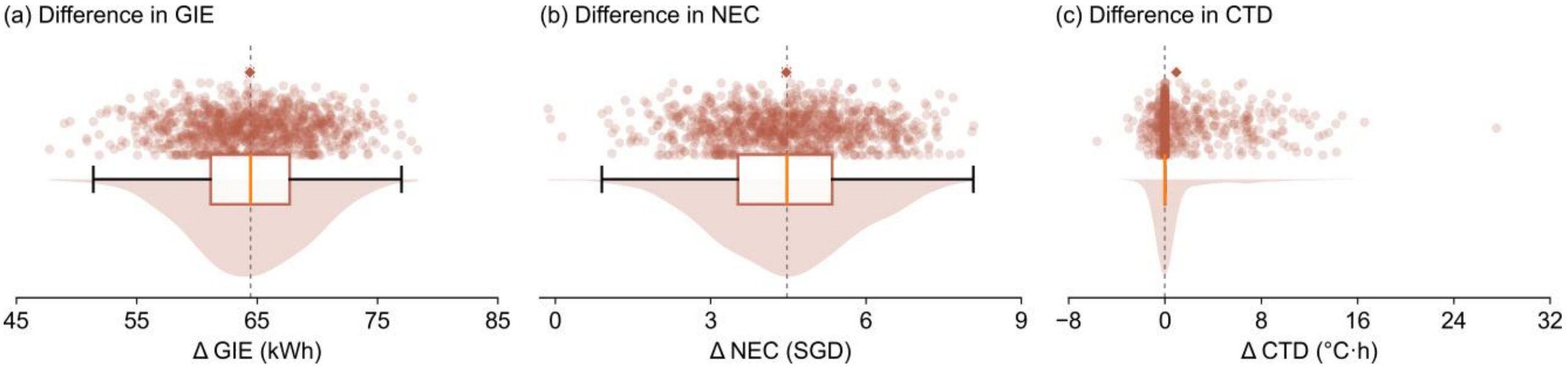

**Fig. 9.** Ablation analysis of MALC with and without economic coordination.

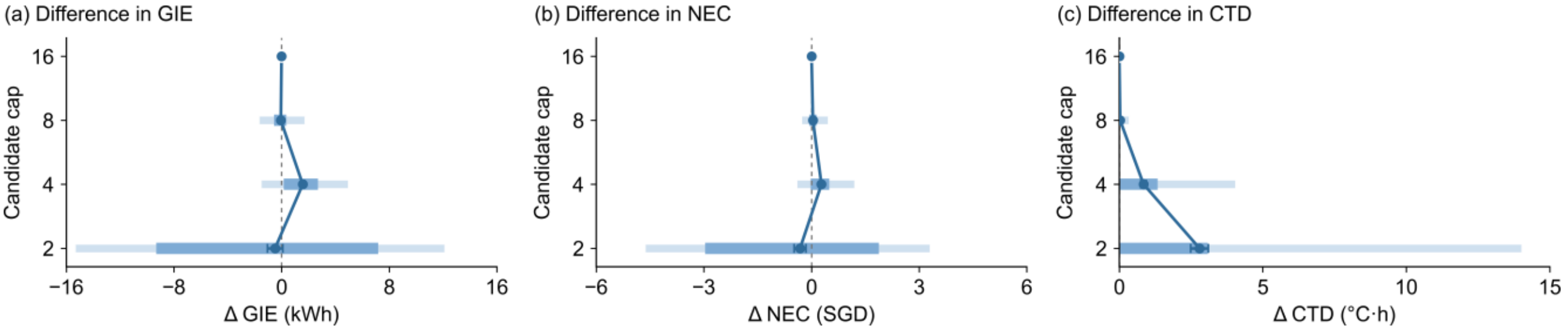

**Fig. 10.** Sensitivity analysis of the candidate cap in MALC.

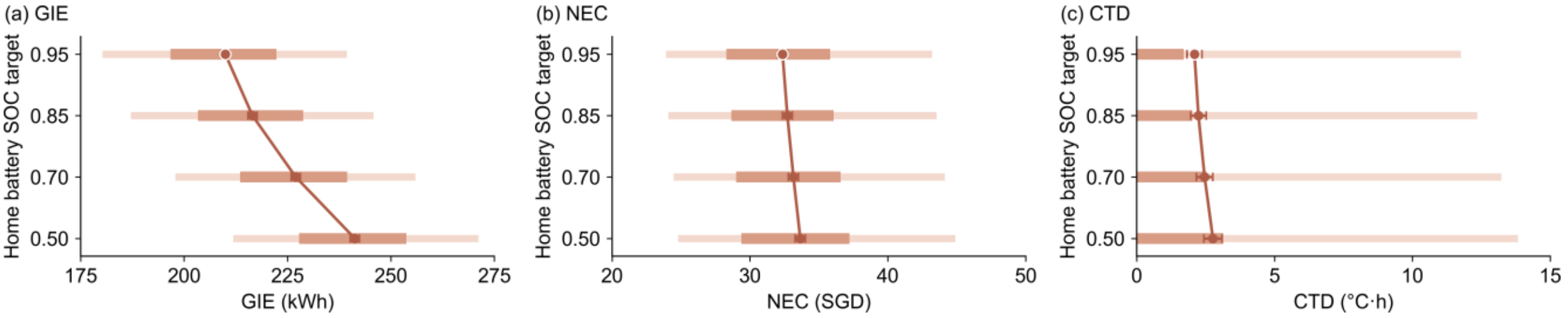

**Fig. 11.** Sensitivity analysis of the home battery SOC target in MALC.

*2) Control Mechanism Ablation.* This analysis examines the contributions of mobility-readiness protection and economic coordination to energy resilience and cost efficiency. Figs. 8 and 9 show paired performance changes relative to full MALC, with dashed lines marking the medians in the distribution panels. Fig. 8(b) additionally shows the pooled MDR difference with a 95% paired bootstrap confidence interval.

As shown in Fig. 8, removing mobility-readiness protection reduces mean GIE by 52.48kWh and NEC by 13.76SGD per case. However, 55.10% of cases exhibit one to three additional missed departures, increasing the mean missed-departure count from 0 to 0.67 per case. Across 8,974 scheduled departures, pooled MDR increases from 0% to 7.51% (674 missed departures), with a 95% paired bootstrap confidence interval of 7.04–7.99 percentage points for the increase. Mobility-readiness protection is therefore essential to prevent economically attractive decisions that compromise departure feasibility. As shown in Fig. 9, removing economic coordination increases mean GIE by 64.40kWh, NEC by 4.46SGD, and CTD from 2.10 to 3.04°C·h. These results demonstrate that economic coordination reduces operating costs and grid dependence while improving thermal comfort through coordinated PV utilization, home battery dispatch, BEV charging, and heat pump operation.

*3) Parameter Sensitivity Analysis.* This analysis examines the candidate cap and home battery SOC target, which determine candidate diversity and reserve availability, respectively. Fig. 10 shows paired performance changes relative to the candidate cap of 16, while Fig. 11 presents performance distributions and mean values under different home battery SOC targets. As shown in Fig. 10, increasing the candidate cap from 2 to 4 reduces mean CTD from 4.89 to 2.94°C·h, while GIE increases from 209.50 to 211.55kWh and NEC from 32.05 to 32.64SGD. Increasing the cap to 8 further reduces CTD to 2.13°C·h. The missed-departure counts at caps of 2, 4, 8, and 16 are 17, 1, 0, and 0, respectively. The differences between caps of 8 and 16 are only 0.03°C·h for CTD, 0.04SGD for NEC, and 0.05kWh for GIE. Despite these marginal differences, a cap of 16 is retained to preserve broader candidate coverage. As shown in Fig. 11, increasing the home battery SOC target from 0.50 to 0.95 reduces mean GIE from 241.27 to 209.98kWh, NEC from 33.65 to 32.37SGD, and CTD from 2.76 to 2.10°C·h. Increasing the target from 0.85 to 0.95 further reduces GIE by 6.57kWh, NEC by 0.35SGD, and CTD by 0.14°C·h. Accordingly, a home battery SOC target of 0.95 is retained.

## *5.5 System Performance Over a Representative Week*

A representative week of typical operating conditions is used to further illustrate the operational differences among the four strategies. Fig. 12 presents the event sequence, BEV schedule, power flows, energy storage states, and indoor temperature trajectories, while Table 2 summarizes the corresponding MDR, USR, CTD, NEC, GIE, and PVCR values.

As shown in Fig. 12(a), the seven-day period contains repeated disturbances affecting grid conditions, PV availability, device operation, and household demand. The BEV schedules, charging power, and SOC trajectories in Figs. 12(b), 12(e), and 12(h) reveal the mobility advantage of MALC over the rule-based strategies. RBC and SA-RBC each experience one missed BEV departure, corresponding to an MDR of 10%, whereas both MPC and MALC maintain zero MDR. Notably, MALC achieves departure feasibility at a lower mean BEV SOC than RBC and SA-RBC. Its SOC trajectory shows sufficient charge before critical departures, illustrating how pre-departure charging and feasibility protection preserve mobility readiness.

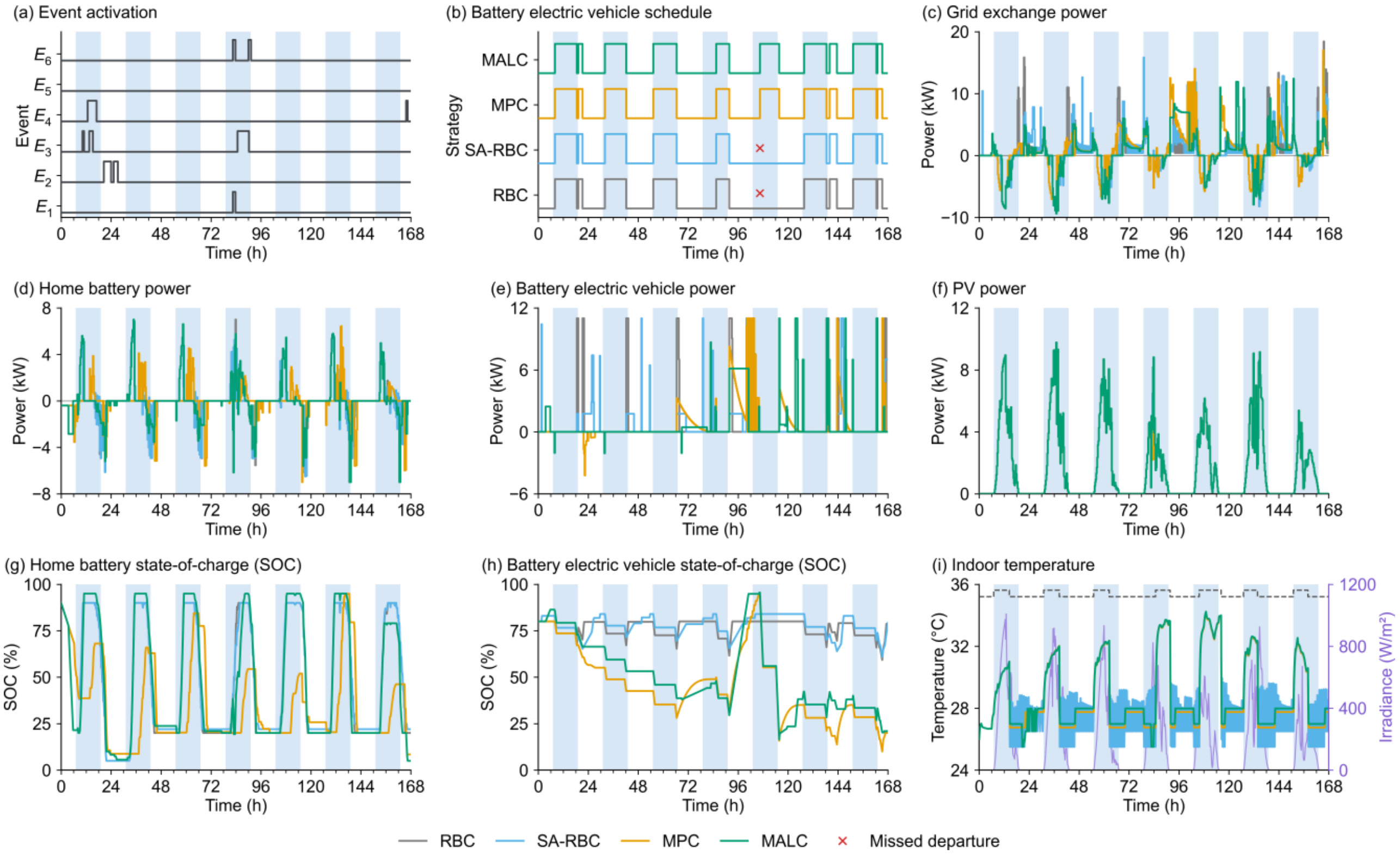

**Fig. 12.** System performance under four control strategies over a representative week. Blue shaded regions indicate daytime periods from 07:00 to 19:00. The gray dashed line in (i) indicates heat pump availability, with elevated segments marking periods when heat pump operation is disabled due to household unoccupancy.

**Table 2**
System performance under four control strategies over a representative week.

| Strategy | MDR | USR | CTD | NEC | GIE | PVCR |
| --- | --- | --- | --- | --- | --- | --- |
| RBC | 10% | 0% | 57.32℃·h | 36.36SGD | 217.28kWh | 0.29% |
| SA-RBC | 10% | 0% | 57.32℃·h | 36.51SGD | 217.40kWh | 0.29% |
| MPC | 0% | 0% | 0℃·h | 43.14SGD | 251.42kWh | 1.58% |
| MALC | 0% | 0% | 0℃·h | 40.33SGD | 222.28kWh | 0.91% |

The power and home battery SOC trajectories in Figs. 12(c)-12(g) explain the difference between MALC and MPC. MPC maintains departure feasibility and zero CTD, while recording the highest weekly GIE of 251.42kWh and NEC of 43.14SGD. MALC coordinates PV use, home battery charging and discharging, and BEV charging more selectively. Consequently, it reduces GIE to 222.28kWh and NEC to 40.33SGD, corresponding to reductions of 29.14kWh and 2.81SGD relative to MPC. RBC and SA-RBC achieve lower NEC values of 36.36SGD and 36.51SGD, respectively, but each misses one BEV departure and incurs 57.32°C·h of CTD. All four strategies maintain zero USR, while both MALC and MPC achieve zero CTD. MALC maintains the indoor temperature at or below the upper comfort bound during the assessed intervals. In addition, MALC achieves a PVCR of 0.91%, compared with 0.29% for both RBC and SA-RBC and 1.58% for MPC.

Overall, the representative week results illustrate the ability of MALC to balance cost efficiency and energy resilience. Compared with MPC, MALC reduces grid imports and electricity costs through coordinated candidate selection and storage operation. Compared with the rule-based controllers, MALC ensures mobility readiness and maintains thermal comfort. These results highlight the advantages of MALC in coordinating mobility, thermal comfort, appliance service, PV utilization, and operating costs.

## 6. Conclusions

To coordinate coupled residential energy resources under supply-side disturbances and demand-side service requirements, this study developed an event-driven HEM strategy based on MALC for improving cost efficiency and energy resilience. The strategy first characterized changing operating conditions through six events describing grid availability, PV generation, storage and charger capability, BEV charging urgency, and household demand requirement. Based on the resulting operating context, function-oriented advisors generate complementary control intents for mobility, thermal comfort, resilience reserves, PV utilization, grid cost, and appliance service, which are then assembled into candidate actions. A deterministic HES evaluator completes the power-balance dispatch, evaluates physical feasibility, and identifies resilience-related deficiencies to support prioritized admissibility and relaxed selection. A multi-head MLP network subsequently predicts the mobility, service, thermal, cost, grid import, and PV curtailment outcomes of the retained candidates, enabling resilience-prioritized and cost-aware online selection. This framework combines learning-based adaptability with deterministic feasibility preservation without relying on direct action regression.

The proposed event-driven HEM strategy was evaluated for a representative residential building in Singapore under randomized seven-day scenarios. MALC achieves zero missed departures across 8,000 cases, with the lowest mean NEC of 27.91SGD and GIE of 201.36kWh among the four control strategies. Compared with MPC, MALC reduces GIE by 8.04% and achieves a mean computation time of 16.27ms, with relatively small trade-offs in appliance service continuity, thermal comfort, and PV utilization. The ablation and sensitivity analyses demonstrate the importance of mobility-readiness protection and economic coordination and support the selection of the candidate cap and home battery SOC target. The representative case further illustrates that the performance advantages of MALC arise primarily from the coordinated temporal allocation of PV generation, grid electricity, home battery storage, and BEV flexibility rather than uniformly conservative operation. These findings highlight the potential of the proposed MALC framework for balancing cost efficiency, energy resilience, and computational efficiency under diverse operating conditions.

## CRediT Authorship Contribution Statement

**Haoxuan Dong**: Conceptualization, Methodology, Resources, Data analysis, Visualization, Writing – original draft. **Liangcai Xu**: Writing – review & editing. **Hussain Kazmi**: Writing – review & editing. **Maomao Hu**: Conceptualization, Methodology, Validation, Writing – review & editing, Supervision, Funding acquisition.

## Declaration of Competing Interest

The authors declare that they have no known competing financial interests or personal relationships that could have appeared to influence the work reported in this paper.

## Data Availability

The data are available from the corresponding author on reasonable request.

## Acknowledgments

This work was supported by the National Research Foundation, Singapore, and the Energy Market Authority, under its Energy Programme (EP Award EMA-EP016-EKJGC-0002).

# Appendix 1. Detailed HES Models

This appendix presents detailed component models and operational constraints for the grid, PV system, home thermal dynamics, heat pump, home battery, BEV, and aggregated appliances.

*1) Power grid model.* The grid is modeled as a bidirectional connection. The effective grid exchange capacity is

$$\bar{P}_{grid}^{t} = \begin{cases} P_{grid}^{max}, & \alpha^t = 0 \\ P_{grid,lim}^{t}, & \alpha^t = 1 \\ 0, & \alpha^t = 2 \end{cases} \tag{A1}$$

where $P_{grid}^{max}$ is the normal grid exchange capacity and $P_{grid,lim}^{t}$ is the temporary capacity under grid limitation. The grid exchange power satisfies

$$-\bar{P}_{grid}^{t} \leq P_{grid}^{t} \leq \bar{P}_{grid}^{t} \tag{A2}$$

For cost accounting, the import power and export power are defined as

$$P_{grid,imp}^{t} = \max(P_{grid}^{t}, 0),\ P_{grid,exp}^{t} = \max(-P_{grid}^{t}, 0) \tag{A3}$$

The cumulative electricity cost evolves as

$$B^{t+1} = B^{t} + \left(\phi_{imp}^{t} P_{grid,imp}^{t} - \phi_{exp}^{t} P_{grid,exp}^{t}\right) \Delta t_h \tag{A4}$$

where $\Delta t_h$ is the time interval expressed in hours.

*2) PV model.* The PV system is modeled as an availability-limited renewable source with derating and curtailment. Let $P_{pv}^{max}$ denote the rated PV power capacity. The available PV power is

$$\bar{P}_{pv}^{t} = \delta^{t} P_{pv}^{max} \tag{A5}$$

The utilized PV power satisfies

$$0 \leq P_{pv}^{t} \leq \bar{P}_{pv}^{t} \tag{A6}$$

Since the available PV power may exceed the amount that can be used by household loads, home battery, and BEV charging, or grid export, the unused PV power is treated as curtailed PV power. The curtailed PV power is defined as

$$P_{pv,cur}^{t} = \bar{P}_{pv}^{t} - P_{pv}^{t} \tag{A7}$$

*3) Home thermal dynamics.* We model the home thermal dynamics using a solar-aware 2R2C model. The discrete-time thermal dynamics are given by

$$T_{w}^{t+1} = T_{w}^{t} + \frac{\Delta t}{C_w} \left( \frac{T_{out}^{t} - \mathcal{T}_{w}^{t}}{R_o} + \frac{T_{in}^{t} - T_{w}^{t}}{R_i} + A_s I_{s}^{t} \right) \tag{A8}$$

$$T_{in}^{t+1} = T_{in}^{t} + \frac{\Delta t}{C_{in}} \left( \frac{T_{w}^{t} - T_{in}^{t}}{R_i} - q_{c}^{t} \right) \tag{A9}$$

where $q_{c}^{t}$ is the cooling rate extracted from the indoor zone by the heat pump and $A_s$ is the effective solar collection area. $R_o$ and $R_i$ are the thermal resistances from the envelope to the outdoor and indoor zones, respectively. $C_w$ and $C_{in}$ are the thermal capacitances of the envelope and indoor air, respectively.

The indoor temperature is required to remain within the desired comfort band

$$T_{min}^{t} \leq T_{in}^{t} \leq T_{max}^{t} \tag{A10}$$

where $T_{min}^{t}$ and $T_{max}^{t}$ are the lower and upper comfort bounds, respectively. This comfort requirement is treated as a relaxable service requirement rather than a hard physical constraint.

*4) Heat pump model.* The heat pump delivers cooling according to a normalized request and an on-off state. The delivered cooling rate is

$$q_{c}^{t} = Q_c u_{hp}^{t} \beta^{t} \tag{A11}$$

where $Q_c$ is the nominal cooling capacity, converted to electrical power using the coefficient of performance $\mathrm{COP}$,

$$P_{hp}^{t} = \frac{q_c^{t}}{\mathrm{COP}} \tag{A12}$$

*5) Home battery model.* The home battery is modeled by an SOC and usable energy capacity $C_{bat}$. To represent $P_{bat}^{t}$ while capturing charging and discharging asymmetry, nonnegative charging and discharging powers are introduced. The net home battery power is

$$P_{bat}^{t} = P_{bat,d}^{t} - P_{bat,c}^{t} \tag{A13}$$

To prevent simultaneous charging and discharging, a binary mode $\gamma^{t} \in \{0,1\}$ is introduced such that

$$0 \leq P_{bat,d}^{t} \leq \gamma^{t} \bar{P}_{bat,d}^{t} \tag{A14}$$

$$0 \leq P_{bat,c}^{t} \leq (1 - \gamma^{t}) \bar{P}_{bat,c}^{t} \tag{A15}$$

where $\bar{P}_{bat,d}^{t}$ and $\bar{P}_{bat,c}^{t}$ are the effective discharge and charge limits, respectively. These limits can be reduced under storage derating events. Let $\eta_{bat,d}$ and $\eta_{bat,c}$ denote discharging and charging efficiencies, respectively. The SOC dynamics are

$$S_{bat}^{t+1} = S_{bat}^{t} + \Delta t_h \left( \frac{\eta_{bat,c}}{C_{bat}} P_{bat,c}^{t} - \frac{1}{\eta_{bat,d} C_{bat}} P_{bat,d}^{t} \right) \tag{A16}$$

with bounds

$$S_{bat}^{min} \leq S_{bat}^{t+1} \leq S_{bat}^{max} \tag{A17}$$

where $S_{bat}^{min}$ and $S_{bat}^{max}$ are the minimum and maximum SOC limits of home battery, respectively.

*6) BEV and mobility model.* The BEV is modeled as a schedule-dependent energy resource that must satisfy mobility requirements while providing charging and discharging flexibility when connected. Its SOC is denoted by $S_{bev}^{t} \in [0,1]$, with usable energy capacity $C_{bev}$.

To preserve the $P_{bev}^{t}$ representation while maintaining a linear formulation, nonnegative discharging and charging powers $P_{bev,d}^{t}$ and $P_{bev,c}^{t}$ are introduced, and define

$$P_{bev}^{t} = P_{bev,d}^{t} - P_{bev,c}^{t} \tag{A18}$$

The charger provides four operating modes: idle, discharging, normal-power charging, and high-power charging. Their binary mode indicators are $b_{bev,0}^{t}, b_{bev,d}^{t}, b_{bev,n}^{t}, b_{bev,h}^{t} \in \{0,1\}$, respectively. Mode feasibility is enforced by

$$b_{bev,0}^{t} + b_{bev,d}^{t} + b_{bev,n}^{t} + b_{bev,h}^{t} = 1 \tag{A19}$$

$$b_{bev,d}^{t} + b_{bev,n}^{t} + b_{bev,h}^{t} \leq \zeta^{t} \tag{A20}$$

so that when $\zeta^{t} = 0$, only the idle mode is allowed. The charging and discharging powers satisfy

$$0 \leq P_{bev,c}^{t} \leq b_{bev,n}^{t} \bar{P}_{bev,n}^{t} + b_{bev,h}^{t} \bar{P}_{bev,h}^{t} \tag{A21}$$

$$0 \leq P_{bev,d}^{t} \leq b_{bev,d}^{t} \bar{P}_{bev,d}^{t} \tag{A22}$$

where $\bar{P}_{bev,n}^{t}$ and $\bar{P}_{bev,h}^{t}$ are the normal-power and high-power charging limits, respectively. $\bar{P}_{bev,d}^{t}$ is the discharging power limit. These limits can be reduced under charger derating events.

Let $\eta_{bev,c}$ and $\eta_{bev,d}$ denote charging and discharging efficiencies, respectively. The BEV SOC dynamics are

$$S_{bev}^{t+1} = S_{bev}^{t} + \Delta t_h \left( P_{bev,c}^{t} \frac{\eta_{bev,c}}{C_{bev}} - \frac{P_{bev,d}^{t}}{\eta_{bev,d} C_{bev}} \right) \tag{A23}$$

The SOC is constrained by

$$S_{bev}^{min} \leq S_{bev}^{t+1} \leq S_{bev}^{max} \tag{A24}$$

where $S_{bev}^{min}$ and $S_{bev}^{max}$ are the minimum and maximum SOC limits of BEV, respectively.

To model mobility demand, let $D^t$ denote the required trip distance at time $t$, and let $\varsigma$ be an empirical consumption factor mapping distance to trip energy. The required trip energy is

$$e_{req}^{t} = \varsigma D^{t} \tag{A25}$$

Let $S_{bev,0}$ denote the reserve SOC used for mobility planning. At the planned departure time $t_d$, the required SOC is

$$S_{bev,req}^{t_d} = \min\left(S_{bev}^{max}, S_{bev,0} + \frac{e_{req}^{t_d}}{C_{bev}}\right) \tag{A26}$$

and mobility readiness requirement is

$$S_{bev}^{t_d} \geq S_{bev,req}^{t_d} \tag{A27}$$

For charging power assessment, the mobility energy gap and time to the next departure are defined as follows:

$$\Delta E_{bev}^{t} = \max(0, (S_{bev,req}^{t_d} - S_{bev}^{t})C_{bev}) \tag{A28}$$

$$\tau_{bev}^{t} = \sum_{\ell=t}^{t_d-1} \zeta^{\ell} \Delta t_h \tag{A29}$$

Normal-power charging is sufficient when $\Delta E_{bev}^{t}$ can be eliminated within the remaining time using the available normal-power charging capability. Otherwise, high-power charging is required when available. This relationship supports mobility-event identification and candidate generation, while Eq. (A27) defines the departure-readiness requirement.

Before the control action at each scheduled departure, the BEV SOC is checked against the minimum energy requirement for completing the trip. If the requirement cannot be satisfied, the trip is canceled and recorded as a missed departure. Otherwise, the BEV SOC during the trip is updated as

$$S_{bev}^{t+1} = S_{bev}^{t} - \frac{e_{drive}^{t}}{C_{bev}} \tag{A30}$$

where $e_{drive}^{t}$ denotes the driving energy consumption during the current time step.

*7) Aggregated non-heat pump appliances model.* Household appliances excluding the heat pump are modeled using three discrete service tiers that reflect prioritized service provision. Let $P_{app,1}^{t}$, $P_{app,2}^{t}$, and $P_{app,3}^{t}$ denote the power demand of the first-, second-, and third-priority appliance groups, respectively. The first tier represents essential non-shiftable demand, such as lighting, refrigeration, and standby loads. The second tier represents water heating demand. The third tier represents flexible noncritical household demand, such as washing or drying appliances.

We introduce binary service indicators $z_{app,1}^{t}, z_{app,2}^{t}, z_{app,3}^{t} \in \{0,1\}$, where $z_{app,i}^{t} = 1$ indicates that the corresponding service tier is activated. Since the first-tier non-shiftable demand is always retained in the service commands, we set

$$z_{app,1}^{t} = 1 \tag{A31}$$

To preserve the priority order among controllable appliance groups, the service indicators satisfy

$$z_{app,1}^{t} \geq z_{app,2}^{t} \geq z_{app,3}^{t} \tag{A32}$$

The aggregated appliance demand retained by the service commands is

$$P_{app}^{t} = P_{app,1}^{t} + z_{app,2}^{t}P_{app,2}^{t} + z_{app,3}^{t}P_{app,3}^{t} \tag{A33}$$

To distinguish controllable service curtailment from physical unmet supply, the total appliance demand before service curtailment is defined as

$$P_{app,req}^{t} = P_{app,1}^{t} + P_{app,2}^{t} + P_{app,3}^{t} \tag{A34}$$

The curtailed appliance power is then given by

$$P_{app,cur}^{t} = P_{app,req}^{t} - P_{app}^{t} \tag{A35}$$

Under the service-priority constraint, only the second- and third-tier appliance groups contribute to controllable appliance curtailment. This quantity is distinguished from $P_{um}^{t}$, which represents residual physical unmet supply after the available generation, grid exchange, storage operation, and controllable service decisions have been considered. The former represents intentional service reduction, whereas the latter represents an unresolved supply shortage rather than an additional energy source.

## Appendix 2. Definitions of the Six Performance Metrics

This appendix specifies the calculation of the six performance metrics introduced in Section 3.2. The MDR is defined over the time steps at which a BEV departure occurs:

$$J_{MDR} = 100\% \times \frac{\sum_{t \in T_{dep}} \mathbb{1}\left(S_{bev}^{t} + \varepsilon_S < S_{bev,min}^{phys} + \frac{e_{req}^{t}}{C_{bev}}\right)}{\left|T_{dep}\right|} \tag{A36}$$

where $\mathbb{1}(\cdot)$ is the indicator function, which equals 1 when the specified condition is satisfied and 0 otherwise. $\mathcal{T}_{dep}$ is the set of BEV departure times, $\left|\mathcal{T}_{dep}\right|$ denotes the cardinality of $\mathcal{T}_{dep}$, $S_{bev}^{t}$ is the BEV SOC before departure-step control, $S_{bev,min}^{phys}$ is the physical minimum SOC, and $\varepsilon_S$ is a numerical tolerance. For evaluations involving multiple cases, MDR is calculated as the ratio of the total number of missed departures to the total number of scheduled departures across all cases. The remaining five metrics are averaged across all evaluated cases.

The USR quantifies actual appliance service loss as

$$J_{USR} = 100\% \times \frac{\sum_{t=1}^{\mathcal{T}} P_{app,uns}^{t} \, \Delta t_h}{\sum_{t=1}^{\mathcal{T}} P_{app,req}^{t} \, \Delta t_h} \tag{A37}$$

where $P_{app,uns}^{t}$ and $P_{app,req}^{t}$ are the actual unserved and requested appliance powers, respectively. Actual appliance service loss includes both intentional curtailment and insufficient power supply. The ratio is zero when the accumulated requested appliance energy in the denominator is zero.

The CTD evaluates accumulated upper-bound comfort violations during comfort evaluation periods:

$$J_{CTD} = \sum_{t=1}^{\mathcal{T}} [T_{in}^{t} - T_{max}^{t}]^{+} \Delta t_h \tag{A38}$$

where $[v]^{+} = \max(0, v)$ and $T_{max}^{t}$ is the upper indoor temperature comfort bound at time $t$.

The NEC represents the accumulated net electricity expenditure:

$$J_{NEC} = \sum_{t=1}^{\mathcal{T}} \left(\phi_{imp}^{t} P_{grid,imp}^{t} - \phi_{exp}^{t} P_{grid,exp}^{t}\right) \Delta t_h \tag{A39}$$

where $P_{grid,imp}^{t}$ and $P_{grid,exp}^{t}$ are the grid import and export powers at time $t$, respectively.

The GIE is obtained by accumulating grid import over the evaluation horizon:

$$J_{GIE} = \sum_{t=1}^{\mathcal{T}} P_{grid,imp}^{t} \, \Delta t_h \tag{A40}$$

The PVCR measures the fraction of available PV energy that is curtailed:

$$J_{PVCR} = 100\% \times \frac{\sum_{t=1}^{\mathcal{T}} P_{pv,cur}^{t} \, \Delta t_h}{\sum_{t=1}^{\mathcal{T}} \bar{P}_{pv}^{t} \, \Delta t_h} \tag{A41}$$

where $P_{pv,cur}^{t}$ and $\bar{P}_{pv}^{t}$ are the curtailed and available PV powers at time $t$, respectively.

## Appendix 3. Activation and Severity Definitions of the Six Operating Events

This appendix specifies the activation and severity calculations for the six operating events introduced in Section 4.2.

*1) Event 1 ($\mathcal{E}_1^{t}$): Grid outage.* The activation state and severity are defined as

$$\mathcal{E}_1^{t} = [\sigma_1^{t}, \rho_1^{t}] = [\mathbb{1}(\alpha^{t} = 2), \sigma_1^{t}] \tag{A42}$$

When $\mathcal{E}_1^t$ is active, the effective grid exchange capacity satisfies $\bar{P}_{grid}^t = 0$, and the HES relies on available PV, the home battery, and the connected BEV to maintain household services.

*2) Event 2 ($\mathcal{E}_2^t$): Grid exchange capability reduction.* The event is characterized by

$$\mathcal{E}_2^t = [\sigma_2^t, \rho_2^t] = [\mathbb{1}(\alpha^t = 1), \sigma_2^t(1 - \frac{\bar{P}_{grid}^t}{P_{grid}^{max}})] \tag{A43}$$

where $P_{grid}^{max}$ is the nominal grid exchange capacity. A larger $\rho_2^t$ indicates a greater reduction in grid exchange capability. When this event is active, the corresponding grid constraint is tightened according to $\bar{P}_{grid}^t$.

*3) Event 3 ($\mathcal{E}_3^t$): PV generation shortfall.* The absolute and relative PV reductions are defined as

$$\Delta P_{pv}^t = \left[\bar{P}_{pv}^{t-1} - \bar{P}_{pv}^t\right]^+ \tag{A44}$$

$$r_{pv}^t = \begin{cases} \dfrac{\Delta P_{pv}^t}{\bar{P}_{pv}^{t-1}}, & \bar{P}_{pv}^{t-1} > 0 \\ 0, & \bar{P}_{pv}^{t-1} = 0 \end{cases} \tag{A45}$$

When an explicit PV derating indicator is unavailable, the event is activated under valid daylight conditions if both the absolute and relative PV reductions exceed their prescribed thresholds:

$$\mathcal{E}_3^t = [\sigma_3^t, \rho_3^t] = \left[\mathbb{1}(\Delta P_{pv}^t \geq \Delta P_{pv}^{th} \wedge r_{pv}^t \geq r_{pv}^{th}), \sigma_3^t \text{clip}(r_{pv}^t, 0,1)\right] \tag{A46}$$

where $\text{clip}(\nu, 0,1)$ limits $\nu$ to $[0,1]$. $\Delta P_{pv}^{th}$ and $r_{pv}^{th}$ are the absolute and relative drop thresholds, respectively.

When an explicit PV derating indicator is available, it takes precedence over Eq. (A46) and directly determines $\sigma_3^t$, while $\rho_3^t$ is determined by the corresponding loss of PV availability. In both cases, $\mathcal{E}_3^t$ represents a reduction in the PV upper bound $\bar{P}_{pv}^t$, rather than introducing an additional physical constraint.

*4) Event 4 ($\mathcal{E}_4^t$): Storage and charger transfer capability reduction*. Let $\bar{P}_{bat,c}^t$ and $\bar{P}_{bat,d}^t$ denote the effective charging and discharging limits of the home battery, and let $\bar{P}_{bev,n}^t$, $\bar{P}_{bev,h}^t$, and $\bar{P}_{bev,d}^t$ denote the effective normal power charging, high power charging, and discharging limits of the BEV interface. Their nominal limits are denoted by $P_{bat,c}^{max}$, $P_{bat,d}^{max}$, $P_{bev,n}^{max}$, $P_{bev,h}^{max}$, and $P_{bev,d}^{max}$. The most restrictive capability ratios of the home battery and BEV interface are

$$\kappa_{bat}^t = \min\left(\frac{\bar{P}_{bat,c}^t}{P_{bat,c}^{max}}, \frac{\bar{P}_{bat,d}^t}{P_{bat,d}^{max}}\right) \tag{A47}$$

$$\kappa_{bev}^t = \min\left(\frac{\bar{P}_{bev,n}^t}{P_{bev,n}^{max}}, \frac{\bar{P}_{bev,h}^t}{P_{bev,h}^{max}}, \frac{\bar{P}_{bev,d}^t}{P_{bev,d}^{max}}\right) \tag{A48}$$

Their event activations and severities are defined as

$$\sigma_{4,bat}^t = \mathbb{1}\{\kappa_{bat}^t < 1\}, \rho_{4,bat}^t = \sigma_{4,bat}^t \text{clip}(1 - \kappa_{bat}^t, 0,1) \tag{A49}$$

$$\sigma_{4,bev}^t = \mathbb{1}\{\kappa_{bev}^t < 1\}, \rho_{4,bev}^t = \sigma_{4,bev}^t \text{clip}(1 - \kappa_{bev}^t, 0,1) \tag{A50}$$

The overall event activation and severity are then defined as

$$\mathcal{E}_4^t = [\sigma_4^t, \rho_4^t] = \left[\max\left(\sigma_{4,bat}^t, \sigma_{4,bev}^t\right), \max\left(\rho_{4,bat}^t, \rho_{4,bev}^t\right)\right] \tag{A51}$$

When $\mathcal{E}_4^t$ is active, the corresponding charging or discharging limits are reduced. If an effective power limit becomes zero, the associated operating mode becomes unavailable.

*5) Event 5 ($\mathcal{E}_5^t$): BEV departure-readiness risk.* The remaining mobility energy gap is

$$\Delta E_{bev}^t = C_{bev}\left[S_{bev,req}^{t_d} - S_{bev}^t\right]^+ \tag{A52}$$

where $C_{bev}$ is the BEV battery capacity. When the BEV is connected and the remaining time $\tau_{bev}^t$ before departure is positive, the average BEV charging power required at the charger interface is

$$P_{bev,req}^t = \begin{cases} \dfrac{\Delta E_{bev}^t}{\eta_{bev,c}\tau_{bev}^t}, & \Delta E_{bev}^t > 0,\ \tau_{bev}^t > 0 \\ 0, & \text{otherwise} \end{cases} \tag{A53}$$

where $\eta_{bev,c}$ is the BEV charging efficiency.

The event is activated when normal-power charging is insufficient to satisfy the departure requirement within the remaining charging time.

$$\mathcal{E}_5^t = [\sigma_5^t, \rho_5^t] = \left[ \mathbb{1}\left(\zeta^t = 1 \wedge \Delta E_{bev}^t > 0 \wedge 0 < \tau_{bev}^t < \infty \wedge P_{bev,req}^t > \bar{P}_{bev,n}^t\right), \sigma_5^t \,\text{clip}\left( \frac{P_{bev,req}^t - \bar{P}_{bev,n}^t}{\max\left(\overline{P}_{bev,h}^t - \overline{P}_{bev,n}^t, \varepsilon_p\right)}, 0, 1 \right) \right] \tag{A54}$$

where $\varepsilon_p$ is a small positive constant used to avoid division by zero. $\bar{P}_{bev,n}^t$ and $\bar{P}_{bev,h}^t$ are the normal and high charging power limits of the BEV interface at time $t$, respectively. The severity is zero when the event is inactive and increases as the required charging power approaches the effective high-power charging limit.

A soft charging stress feature is also used to identify emerging mobility urgency before the hard event activation condition is reached.

*6) Event 6 ($\mathcal{E}_6^t$): Household demand stress.* Let $P_{hp,req}^t$ denote the heat pump power request determined from the indoor temperature, comfort bounds, and thermal service indicator. The requested non-BEV household demand $P_{L,req}^t$ is

$$P_{L,req}^t = P_{hp,req}^t + P_{app,1}^t + P_{app,2}^t + P_{app,3}^t \tag{A55}$$

where $P_{app,1}^t$, $P_{app,2}^t$, and $P_{app,3}^t$ are the requested powers of the three appliance priority tiers. The total demand requirement is

$$P_{pre}^t = P_{L,req}^t + P_{bev,req}^t \tag{A56}$$

where $P_{bev,req}^t = 0$ when no BEV charging requirement exists. The demand requirement threshold is related to the effective grid exchange capacity:

$$P_{pre,th}^t = \theta_{grid} \bar{P}_{grid}^t \tag{A57}$$

where $\theta_{grid} \in (0,1]$ is the fraction of the effective grid capacity above which the requested household demand is regarded as stressed. The household demand requirement event based on relative household demand is defined as

$$\mathcal{E}_6^t = [\sigma_6^t, \rho_6^t] = \left[ \mathbb{1}\left(P_{pre}^t > P_{pre,th}^t\right), \sigma_6^t \text{clip}\left( \frac{P_{pre}^t - P_{pre,th}^t}{\max\left(P_{grid}^{max}, \bar{P}_{grid}^t, P_{pre}^t\right)}, 0, 1 \right) \right] \tag{A58}$$

where $P_{pre,th}^t$ is the household demand threshold determined by the effective grid exchange capacity. Unlike the feasibility shaping events, $\mathcal{E}_6^t$ does not directly modify a device-level physical limit. Instead, it identifies elevated competition for the shared household power and energy resources and affects the priorities used for candidate generation and selection.

## Appendix 4. Detailed Advisor Logic

This appendix summarizes the rules of the six function-oriented advisors. Each advisor generates local operating alternatives rather than complete HES action. The resulting intents are subsequently assembled into candidate actions and evaluated using the deterministic HES model.

*1) Mobility advisor.* The mobility advisor uses the BEV SOC, plug-in status, mobility energy gap, remaining time before the next departure, required charging power, schedule-based departure requirement, and effective BEV charging and discharging limits. An idle intent is always retained and is the only option when the BEV is disconnected.

When a positive mobility energy gap exists, a normal-power charging intent is retained. Normal-power charging is sufficient when

$$0 < P_{bev,req}^t \leq \bar{P}_{bev,n}^t \tag{A59}$$

The corresponding charging power is limited by the effective normal-power charging capability. A high-power charging intent is additionally included when

$$P_{bev,req}^t > \bar{P}_{bev,n}^t \tag{A60}$$

and high-power charging remains available. High-power charging may also be included when the schedule-based readiness assessment indicates that normal-power charging may become insufficient because of limited remaining plug-in opportunity, an approaching departure, or a large SOC gap. When the required charging power exceeds the available high-power limit, the charging power is restricted by the effective charger capability.

A vehicle-to-home intent may be generated for shortage support or economic coordination. It is retained only when the BEV is connected, discharging capability is available, and sufficient BEV energy remains to protect the next departure requirement.

*2) Thermal advisor.* The thermal advisor uses the indoor and outdoor temperatures, comfort bounds, temperature setpoint, comfort-service schedule, routine heat pump schedule, and available PV power. Let $\Delta T_{off}$ and $\Delta T_{full}$ denote the margins used for heat pump intent generation. The off intent is always retained and is the only available heat pump intent when the heat pump is unavailable

$$T_{in}^{t} \leq T^{min} + \Delta T_{off} \tag{A61}$$

This condition prevents unnecessary overcooling. When comfort service is required and the indoor temperature remains within the comfort band, partial-cooling intents are included. Partial cooling may also be retained when the indoor temperature is above the setpoint but has not approached the upper comfort bound.

Full cooling is included when

$$T_{in}^{t} \geq T^{max} - \Delta T_{full} \tag{A62}$$

or when the current outdoor condition indicates that the available partial-cooling levels may be insufficient to maintain the upper comfort bound.

During scheduled heat pump off periods, the off intent remains the default. With sufficient PV power, precooling intents may also be included if the indoor temperature remains sufficiently above the lower comfort bound. The resulting candidates are checked using the one-step thermal model to prevent lower-bound violations.

*3) Resilience-reserve advisor.* The resilience-reserve advisor uses the home battery SOC, effective charging and discharging limits, and the current grid and household demand conditions. Let $S_{bat,res}^{t}$ denote the home battery reserve target at time $t$. The predefined normal-operation and stressed-operation reserve targets are denoted by $S_{bat,res}^{nor}$ and $S_{bat,res}^{str}$, respectively, and satisfy

$$S_{bat}^{min} \leq S_{bat,res}^{nor} < S_{bat,res}^{str} \leq S_{bat}^{max} \tag{A63}$$

The applicable reserve target is selected as

$$S_{bat,res}^{t} = \begin{cases} S_{bat,res}^{str}, & \sigma_1^t = 1 \text{ or } \sigma_2^t = 1 \text{ or } \sigma_6^t = 1 \\ S_{bat,res}^{nor}, & \text{otherwise} \end{cases} \tag{A64}$$

An idle intent is always retained. Reserve charging is included when the SOC is below $S_{bat,res}^{t}$ and charging capability is available. Shortage-support discharging is included during a grid outage, grid exchange limitation, or household demand stress when discharging capability is available and the resulting SOC remains within its physical bounds.

The reserve target is not treated as a hard SOC limit. Stored energy may be used below this target when necessary to maintain higher-priority household services. The resulting reserve shortfall is therefore treated as a resilience-related deficiency rather than a physical violation.

*4) PV-utilization advisor.* The PV-utilization advisor uses available PV power, retained household demand, BEV charging demand, storage charging capability, and grid export capability. Its default allocation preference is: household demand → urgent BEV charging → home battery reserve charging → grid export → PV curtailment.

Household demand is considered first. When PV surplus and a BEV charging requirement are both present, a PV-to-BEV preference is included. When additional PV surplus remains, a home battery charging preference may also be included. Residual PV power is assigned to grid export or curtailment according to the available grid exchange and storage capabilities. These preferences guide candidate construction but do not independently determine the final dispatch. Device charging feasibility, final PV utilization, grid exchange, and PV curtailment are determined through candidate construction and the subsequent power-balance projection.

*5) Grid-cost advisor.* The grid-cost advisor uses the electricity import tariff, effective grid exchange capacity, BEV charging urgency, remaining time before departure, and the current grid and household demand conditions.

A normal grid-use intent is retained whenever grid exchange is available. A charging-deferral intent may also be generated when grid capacity is limited, household demand stress is active, or the current grid use is economically unfavorable. The deferral intent applies only to nonurgent BEV charging. BEV charging is not deferred when

$$P_{bev,req}^{t} > \bar{P}_{bev,n}^{t} \tag{A65}$$

or when the schedule-based readiness assessment indicates that deferral would make the required departure SOC unreachable. Thus, mobility-readiness takes priority over cost-aware charging deferral.

Because the representative residence uses fixed import and export prices, the tariff values mainly affect the cost evaluation of candidate actions. Grid availability, effective grid capacity, PV availability, household demand stress, and BEV charging urgency have a greater influence on the generated grid-use and charging-deferral intents.

*6) Appliance-service advisor.* Full appliance service is always included:

$$\left(z_{app,1}^{t}, z_{app,2}^{t}, z_{app,3}^{t}\right) = (1,1,1) \tag{A66}$$

During a grid outage, grid exchange limitation, or household demand stress, the following reduced-service alternatives may also be included:

$$\left(z_{app,1}^{t}, z_{app,2}^{t}, z_{app,3}^{t}\right) = (1,1,0) \tag{A67}$$

$$\left(z_{app,1}^{t}, z_{app,2}^{t}, z_{app,3}^{t}\right) = (1,0,0) \tag{A68}$$

The third-priority appliance group is therefore curtailed before the second-priority group, while the first-priority demand is always retained in the service commands. Controllable appliance curtailment and residual physical unmet supply are recorded separately.

Compatible intents from the six advisors are combined into candidate actions with the action structure defined in Eq. (3). Combinations involving simultaneous charging and discharging, inconsistent BEV modes, BEV operation while unplugged, or invalid appliance-service priorities are removed. PV utilization, grid exchange, and residual unmet supply are then completed through the bus power-balance projection. The projection also prevents direct home battery-to-grid and BEV-to-grid discharge. Candidate combinations that produce the same executable action within the prescribed duplicate tolerance are merged. If the number of unique candidates exceeds the prescribed candidate cap, a diversity-preserving subset is retained so that alternatives with different heat pump levels, home battery modes, BEV modes, and appliance service levels remain represented. The resulting candidates form $\mathcal{U}_0^t$.

A balancing candidate is also retained as a fallback alternative. Under constrained operating conditions, it uses available storage support while retaining the requested appliance service, and any unavoidable residual supply shortage is represented by $P_{um}^t$. Under normal conditions, it provides an idle-storage reference candidate. The balancing candidate remains subject to the same power-balance projection and physical-feasibility evaluation as all other candidates.

## Appendix 5. Deterministic Candidate Evaluation and Relaxed Selection

This appendix provides detailed calculations of the deterministic diagnostics introduced in Eq. (13), together with the implementation of the candidate screening and lexicographic relaxed selection in Eqs. (14)-(17).

*1) Evaluation procedure.* For each candidate $u_j^t$, the evaluator first applies the event-dependent grid, PV, home battery, and BEV limits. The advisor intents are then converted into device operating modes and control variables.

The bus power-balance projection determines $P_{pv,j}^t$, $P_{grid,j}^t$, and $P_{um,j}^t$. The one-step HES model subsequently calculates the candidate-dependent next-step state and the immediate cost- and energy-related quantities. Physical-feasibility, mobility-readiness, and resilience-related diagnostics are evaluated only after this internally consistent dispatch has been obtained.

*2) Physical-feasibility diagnostics.* For candidate $u_j^t$, the physical-feasibility diagnostic vector is defined as

$$d_{phy,j}^t = [d_{bal,j}^t, d_{grid,j}^t, d_{pv,j}^t, d_{hp,j}^t, d_{bat,j}^t, d_{bev,j}^t, d_{app,j}^t, d_{exp,j}^t]^\top \tag{A69}$$

where $d_{bal,j}^t$ is the home energy bus power-balance residual, $d_{grid,j}^t$ is the violation of the effective grid exchange limit, $d_{pv,j}^t$ is the violation of the PV utilization bounds, and $d_{hp,j}^t$ is the inconsistency between the heat pump command, operating state, cooling output, and electrical power. The quantities $d_{bat,j}^t$ and $d_{bev,j}^t$ are the maximum violations of the home battery and BEV constraints. They cover effective charging and discharging limits, charge-discharge exclusivity, operating-mode consistency, and next-step SOC bounds. The BEV diagnostic additionally covers plug-in availability and charger-mode consistency. The quantity $d_{app,j}^t$ measures violation of the appliance-service priority constraints, while $d_{exp,j}^t$ identifies prohibited direct home battery-to-grid or BEV-to-grid discharge.

All components are nonnegative and become zero when the corresponding requirements are satisfied. The physical-feasibility tolerance in Eq. (14) accounts only for numerical and power-projection errors. It does not relax any device limit, SOC bound, operating-mode requirement, appliance priority, or storage-to-grid export restriction. Candidates rejected by Eq. (14) are excluded from the resilience admissible set.

*3) Mobility-readiness gap.* Let $S_{bev,j}^{t+1}$ denote the next-step BEV SOC produced by candidate $u_j^t$. The maximum reachable departure SOC is estimated as

$$S_{bev,rh,j}^{t_d} = min\left(S_{bev}^{max}, S_{bev,j}^{t+1} + \frac{\eta_{bev,c}\bar{P}_{bev,c}^t\bar{\tau}_{bev}^t}{C_{bev}}\right) \tag{A70}$$

where $\bar{\tau}_{bev}^t$ is the remaining plug-in duration excluding the current control interval, and $\bar{P}_{bev,c}^t$ is the conservative effective charging power limit used for departure reachability assessment.

The effective charging limits in this expression already account for charger availability and derating. The corresponding departure reachability gap is

$$g_{mob,j}^t = C_{bev}\max\left(0, S_{bev,req}^{t_d} - S_{bev,rh,j}^{t_d}\right) \tag{A71}$$

A zero value indicates that the departure requirement remains reachable. A positive value represents the departure energy that cannot be recovered using the remaining plug-in duration and available charging capability. The near-departure readiness gap $g_{near,j}^t$ measures the candidate's shortfall in meeting the charging progress requirement for the current control interval when near-departure protection is active. Actual departure feasibility is evaluated using the BEV SOC before departure-step control, as specified in Appendix 2. If no future departure is available in the schedule, both gaps are set to zero. These deterministic quantities evaluate schedule-based mobility readiness and are distinct from the MDR-related candidate outcome target in Eq. (18).

*4) Resilience-related diagnostics.* For candidate $u_j^t$, the resilience-related diagnostic vector is defined as

$$d_{res,j}^t = [P_{um,j}^t, P_{app,uns,j}^t, v_{th,j}^t, g_{bat,res,j}^t, g_{pre,j}^t]^\top \tag{A72}$$

where $P_{app,uns,j}^t$ denotes the actual unserved appliance power, and $g_{pre,j}^t$ denotes the precooling gap, which quantifies the deficiency in meeting the applicable precooling requirement. The actual unserved appliance power for candidate $j$ is

$$P_{app,uns,j}^t = P_{app,req}^t - P_{app,del,j}^t \tag{A73}$$

where $P_{app,del,j}^t$ is the actual appliance power delivered under candidate $u_j^t$.

Let $T_{in,j}^{t+1}$ denote the next-step indoor temperature produced by candidate $u_j^t$ at time $t$. The thermal risk is

$$v_{th,j}^t = \begin{cases} \left[T_{in,j}^{t+1} - T_{max}^t\right]^+ + \left[T_{min}^t - T_{in,j}^{t+1}\right]^+ & \sigma_5^t = 1, \\ \alpha_{th}[T_{in,j}^{t+1} - \left(T_{max}^t + \Delta T_{guard}\right)]^+ & \text{otherwise} \end{cases} \tag{A74}$$

The thermal risk accounts for both upper and lower comfort bound violations when comfort service or mobility protection is active. Otherwise, a reduced penalty is applied to excessive indoor temperature. $\alpha_{th}$ is the reduced thermal penalty coefficient, and $\Delta T_{guard}$ is the temperature guard margin.

Let $S_{bat,j}^{t+1}$ denote the predicted next-step home battery SOC under candidate $u_j^t$. The home battery reserve gap is

$$g_{bat,res,j}^{t} = C_{bat}\max\left(0, S_{bat,res}^{t} - S_{bat,j}^{t+1}\right) \tag{A75}$$

The reserve gap is evaluated only when the grid is operating normally and reserve protection is activated based on current operating conditions and upcoming household service requirements derived from the baseline timetable, and is set to zero otherwise. A zero value indicates that the applicable reserve target is maintained or inactive. A positive value represents the stored-energy shortfall below that target. Reserve insufficiency is treated as a resilience-related deficiency because stored energy may need to be used to maintain higher-priority services.

*5) Service-safe and relaxed selection.* The resilience admissible and relaxed candidate sets are constructed according to Eqs. (15) and (16). When the resilience admissible set is empty, the relaxed comparison is performed over all evaluated candidates, with physical feasibility assigned the highest priority.

The candidate diagnostics are compared in the following lexicographic order:

$$\begin{aligned}
& b_{phy,j}^{t}\& \rightarrow g_{mob,j}^{t} \rightarrow g_{near,j}^{t} \rightarrow g_{bat,res,j}^{t} \rightarrow g_{pre,j}^{t} \rightarrow P_{app,uns,j}^{t} \\
& \quad \rightarrow P_{um,j}^{t} \rightarrow v_{th,j}^{t} \rightarrow g_{bev,res,j}^{t} \rightarrow y_{NEC,j}^{t} \rightarrow y_{GIE,j}^{t} \rightarrow E_{spill,j}^{t}
\end{aligned} \tag{A76}$$

where $b_{phy,j}^{t}$ is a binary indicator of physical constraint violation, and $g_{bev,res,j}^{t}$ denotes the BEV reserve gap, which quantifies the deficiency in meeting the applicable BEV reserve requirement. The lexicographic sequence defines the evaluation vector $l_j^t$ in Eq. (16). Improvement in a lower priority quantity cannot compensate for deterioration in a higher priority quantity. A single fallback candidate is retained according to the prescribed lexicographic order.

## Appendix 6. Offline Supervised Multi-head MLP Training

The multi-head MLP network is trained offline using candidate evaluation data collected from simulated rollouts under baseline, individual-event, compound-event, and stress-enriched conditions. Safe, random-safe, and $\epsilon$-greedy behavior policies are used to improve the coverage of operating states and candidate actions. At each sampled state, the features and deterministic evaluation results of all evaluated candidates are recorded, while only one control-eligible candidate is executed to advance the HES trajectory. The remaining candidates are retained as counterfactual training samples. The candidate outcome targets are constructed according to Section 4.3 using a one-step horizon, corresponding to one control interval. Each sample contains the network input in Eq. (19), the six primary targets in Eq. (18), auxiliary numerator and denominator targets for USR and PVCR, and occurrence labels for MDR, USR, CTD, and PVCR. Each occurrence label is determined according to whether the corresponding target exceeds its metric-specific threshold.

To control dataset size while preserving candidate diversity and rare outcomes, behavior-selected candidates and samples from sparsely represented target ranges are preferentially retained, followed by stratified sampling across scenarios, stress profiles, targets, and value intervals. Complete rollout episodes, rather than individual candidate samples, are assigned to the training and validation subsets to prevent samples from the same trajectory from appearing in both subsets. Feature-standardization statistics are estimated only from the training subset and are fixed for validation and online deployment. During training, sparse positive samples receive higher sampling probabilities and larger loss weights, while classification weights are determined from the positive and negative sample frequencies in the training data.

The network parameters are obtained by minimizing the weighted composite loss

$$\begin{aligned}
\mathcal{L} = & \sum_{k \in \mathcal{M}} \lambda_{r,k} \mathcal{L}_{r,k} + \sum_{k \in \mathcal{M}_l} \lambda_{l,k} \mathcal{L}_{l,k} + \sum_{k \in \mathcal{M}_o} \lambda_{o,k} \mathcal{L}_{o,k} + \sum_{r \in \mathcal{M}_a} \lambda_{a,r} \mathcal{L}_{a,r} \\
& + \sum_{k \in \{USR,PVCR\}} \lambda_{c,k} \mathcal{L}_{c,k} + \sum_{k \in \{\mathrm{USR,PVCR}\}} \lambda_{m,k} \mathcal{L}_{m,k} + \lambda_{rank} \mathcal{L}_{rank}
\end{aligned} \tag{A77}$$

where $\mathcal{M}$ is the set of six primary candidate outcome targets, $\mathcal{M}_l$ is the subset of nonnegative targets, $\mathcal{M}_o$ is the subset with occurrence-classification heads, and $\mathcal{M}_a$ is the set of auxiliary numerator and denominator targets. The terms $\mathcal{L}_{r,k}$, $\mathcal{L}_{l,k}$, and $\mathcal{L}_{o,k}$ denote the primary regression, log-space regression, and occurrence-classification losses for target $k$, respectively. The term $\mathcal{L}_{a,r}$ denotes the auxiliary regression loss for target $r$, while $\mathcal{L}_{c,k}$ denotes the ratio-related loss for USR or PVCR. The terms $\mathcal{L}_{m,k}$ and $\mathcal{L}_{\mathrm{rank}}$ denote the conditional magnitude regression loss for positive USR or PVCR samples and the pairwise candidate ranking loss, respectively. The coefficients $\lambda_{r,k}$, $\lambda_{l,k}$, $\lambda_{o,k}$, $\lambda_{a,r}$, $\lambda_{c,k}$, $\lambda_{m,k}$, and $\lambda_{\text{rank}}$ control the contributions of the corresponding loss terms.

The primary regression term is a scale-normalized Huber loss, with target-specific scales estimated from the training subset to account for differences in units and numerical ranges. Additional weights are assigned to sparse positive samples. The log-space term improves relative accuracy for nonnegative, long-tailed targets, while the occurrence-classification term uses weighted binary cross-entropy to supervise the MDR, USR, CTD, and PVCR occurrence heads. The auxiliary term supervises the numerator and denominator quantities underlying USR and PVCR using scale-normalized and log-space regression. The ratio-related term further constrains the ratios reconstructed from these auxiliary predictions against the corresponding primary targets. Denominator-dependent confidence weights and additional emphasis on positive upper-tail samples are applied to improve the prediction of informative service-loss and PV-curtailment outcomes. The conditional magnitude regression term improves the magnitude prediction of positive USR and PVCR outcomes. The pairwise ranking term improves the consistency between predicted and target candidate rankings.

The network is optimized using AdamW with gradient clipping. After each epoch, validation performance is evaluated using a weighted criterion based on the scale-normalized mean absolute error and root mean square error of the six primary targets, together with the coefficient of determination and positive-class F1 score for USR and PVCR. Early stopping is applied when the validation criterion does not improve for the prescribed number of epochs. The network parameters associated with the lowest validation criterion are retained together with the feature scaler estimated from the training subset. Both remain fixed during online deployment, and no online parameter updating is performed.

## Appendix 7. Case Configuration and Randomization Tables

**Table A1**
Key system and model parameters of the representative Singapore residence.

| Parameter | Value | Parameter | Value |
| --- | --- | --- | --- |
| Rated PV capacity | 10kW | BEV charge/discharge efficiency | 0.95 |
| Grid exchange capacity | 25kW | BEV energy consumption factor | 0.199kWh/km |
| Electricity import/export tariff | 0.2911/0.2122SGD/kWh | Daytime indoor temperature setpoint | 26°C |
| Home battery capacity | 12kWh | Nighttime indoor temperature setpoint | 27°C |
| Initial SOC of home battery | 0.90 | Daytime setpoint period | 07:00-22:00 |
| Operational minimum SOC of home battery | 0.20 | Temperature upper deviation | 1°C |
| Physical minimum SOC of home battery | 0.05 | Effective solar gain area | 12.0022$m^2$ |
| Power limit of home battery | 7kW | Solar gain coefficient | 1 |
| Home battery charge/discharge efficiency | 0.95 | Envelope-to-outdoor thermal resistance | 0.5313°C/kW |
| BEV battery capacity | 82.50kWh | Envelope-to-indoor thermal resistance | 0.6421°C/kW |
| Initial SOC of BEV | 0.80 | Envelope thermal capacitance | 98.2237kWh/°C |
| Operational minimum SOC of BEV | 0.20 | Indoor air thermal capacitance | 0.5659kWh/°C |
| Physical minimum SOC of BEV | 0.05 | Nominal heat pump cooling capacity | 25kW |
| BEV normal charging power limit | 7kW | Heat pump COP | 5.50 |
| BEV high-power charging limit | 11kW | Maximum heat pump electrical input power | 4.55kW |
| BEV V2H discharging power limit | 7kW | Initial indoor temperature | 26°C |

**Table A2**
Baseline household timetable.

| Item | Weekdays | Saturday | Sunday |
| --- | --- | --- | --- |
| Occupancy away period | child: 07:15-14:00<br>parents: 07:30-18:00<br>helper: 07:00-08:15 and 13:45-14:15 | family: 13:00-20:00 | family: 10:00-20:00 |
| Heat pump off period | 07:00-13:00 | 13:00-19:00 | 10:00-19:00 |
| BEV travel | departure: 07:30<br>arrival: 18:00<br>round-trip distance: 52km/day<br>driving duration: 90min | departure: 13:00<br>arrival: 20:00<br>round-trip distance: 100km/day<br>driving duration: 120min | departure: 10:00<br>arrival: 20:00<br>round-trip distance: 180km/day<br>driving duration: 180min |
| Non-shiftable base load | All day, 0.40kW | All day, 0.40kW | All day, 0.40kW |
| Washing machine | 07:00-09:00, 2kW | 07:00-09:00, 2kW | 07:00-09:00, 2kW |
| Water heater | 21:00-22:00, 3kW | 21:00-22:00, 3kW | 21:00-22:00, 3kW |
| Desktop PC | 20:00, 120min, 0.25kW, $p$=0.75 | 20:30, 120min, 0.25kW, $p$=0.50 | 20:30, 120min, 0.25kW, $p$=0.50 |
| Kettle | 06:30, 10min, 1.20kW, $p$=1.00<br>12:00, 10min, 1.20kW, $p$=0.25<br>20:15, 10min, 1.20kW, $p$=0.50 | 06:30, 10min, 1.20kW, $p$=1.00<br>12:00, 10min, 1.20kW, $p$=0.50<br>20:15, 10min, 1.20kW, $p$=0.25 | 06:30, 10min, 1.20kW, $p$=1.00<br>12:00, 10min, 1.20kW, $p$=0.50<br>20:15, 10min, 1.20kW, $p$=0.25 |
| Microwave | 06:30, 15min, 0.70kW, $p$=0.25<br>12:00, 30min, 0.70kW, $p$=0.75<br>18:00, 15min, 0.70kW, $p$=0.25 | 08:00, 15min, 0.70kW, $p$=0.25<br>11:30, 15min, 0.70kW, $p$=0.50<br>17:00, 15min, 0.70kW, $p$=0.25 | 08:00, 15min, 0.70kW, $p$=0.25<br>11:30, 15min, 0.70kW, $p$=0.50<br>17:00, 15min, 0.70kW, $p$=0.25 |
| Oven | 12:00, 30min, 1.80kW, $p$=0.25<br>18:00, 30min, 1.80kW, $p$=0.50 | 11:30, 60min, 1.80kW, $p$=0.25<br>18:45, 45min, 1.80kW, $p$=0.25 | 11:30, 60min, 1.80kW, $p$=0.25<br>18:45, 45min, 1.80kW, $p$=0.25 |
| Rice cooker | 11:00, 45min, 0.75kW, $p$=0.25<br>17:00, 45min, 0.75kW, $p$=1.00 | 11:00, 45min, 0.75kW, $p$=0.75 | 11:00, 45min, 0.75kW, $p$=0.75 |
| Other appliances | 20:00, 30min, 2.00kW, $p$=0.25 | 21:00, 30min, 2.00kW, $p$=0.25 | 21:00, 30min, 2.00kW, $p$=0.25 |

Note: $p$ denotes the activation probability used to generate the realized discretionary appliance event. The baseline timetable retains the nominal event information.

**Table A3**
Randomization ranges and operating-event settings.

| Item | Random variation |
| --- | --- |
| Occupancy away period | start time: ±30min, end time: ±30min |
| BEV departure and arrival time | ±30min |
| BEV trip distance | weekdays: +0% to +20%, saturday: ±50%, sunday: ±100% |
| Appliance operation | start time: ±30min, duration: ±50%, power: ±25% |
| Grid outage or grid exchange capability reduction | 1-3 events/week; duration: 0.5-6 h; outage probability: 0.50; remaining grid capacity: 10-90% |
| PV generation shortfall | 1-3 events/week; duration: 0.5-6h; remaining PV capacity: 50-95% |
| Storage and charger transfer capability reduction | 1-3 events/week; duration: 0.5-6h; remaining charging/discharging capability: 0-90% |
| Emergency extra trip | 1-3 events/week; additional trip distance: 5-60km; advance notice: 0.5-1.5h; away duration: 0.5-4h |
| Household demand stress | 1-3 events/week; duration: 0.5-2h; additional household demand: 1-3kW |

Note: The stated percentages denote the remaining available capacity during the corresponding operating condition.